\documentclass[10pt,twocolumn,letterpaper]{article}

\usepackage[pagenumbers]{cvpr}

\usepackage{cuted}

\usepackage{currfile}

\usepackage{caption}

\usepackage{amsmath,amsfonts,bm}

\def\eqref#1{(\ref{#1})}

\def\1{\bm{1}}

\DeclareMathAlphabet{\mathsfit}{\encodingdefault}{\sfdefault}{m}{sl}
\SetMathAlphabet{\mathsfit}{bold}{\encodingdefault}{\sfdefault}{bx}{n}

\usepackage{url}
\usepackage{pifont}
\usepackage{enumitem}
\usepackage{multirow}
\usepackage{colortbl}
\usepackage{amssymb}
\usepackage{dsfont}
\usepackage{algorithm}
\usepackage{balance}
\usepackage[noend]{algpseudocode}
\newcommand{\cmark}{\textcolor{ForestGreen}{\ding{51}}}\newcommand{\xmark}{\textcolor{BrickRed}{\ding{55}}}

\definecolor{cvprblue}{rgb}{0.21,0.49,0.74}
\colorlet{best}{cvprblue!22}
\colorlet{second}{yellow!12}
\usepackage[pagebackref,breaklinks,colorlinks,allcolors=cvprblue]{hyperref}

\def\confName{CVPR}
\def\confYear{2027}

\title{FleetAlign: Aligning Embodied Multi-Agent Systems \\ against Compounding Gray Failure}

\author{Wonyong Jeong$^{1,2}$\qquad Sowon Kim$^{2}$\qquad Gunhee Kim$^{2}$\\
{\normalsize $^{1}$KAIST\qquad $^{2}$Seoul National University}\\
{\tt\small wyjeong@kaist.ac.kr, \{kwish, gunhee\}@snu.ac.kr}}

\newcommand{\panel}[2]{{\sbox0{#2}\leavevmode\usebox0\llap{\raisebox{\dimexpr\ht0+3pt\relax}{\makebox[\wd0][l]{\small\textbf{#1}}}}}}

\begin{document}

\twocolumn[{
\renewcommand\twocolumn[1][]{#1}
\maketitle
\vspace{-24pt}

\begin{center}
\includegraphics[width=\linewidth]{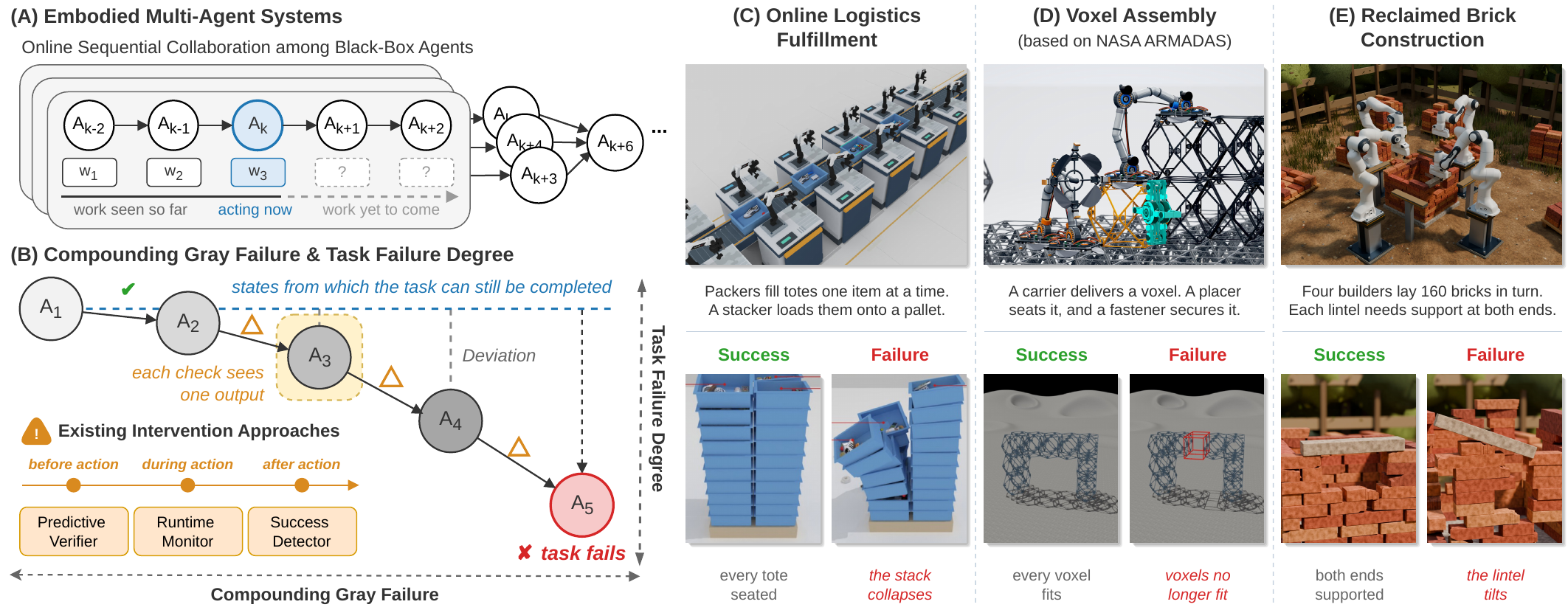}
\captionsetup{skip=6pt}
\captionof{figure}{\textbf{Compounding Gray Failure in Embodied Multi-Agent Systems.}
(A) Agents in parallel groups collaborate online through successive physical handovers, while future inputs remain unknown.
(B) Existing approaches check one output at a time, so every handover can pass while the work drifts toward failure, measured by CGF across handovers and the task failure degree (TFD) at the end.
(C--E) Successes and failures in CGF-Bench's Logistics Fulfillment, Voxel Assembly and Reclaimed Brick Construction tasks.}
\label{fig:teaser}
\end{center}
\vspace{2pt}
}]

\begin{abstract}
Multi-Agent Systems (MAS), widely studied with language-model agents, are increasingly extending to embodied agents that collaborate toward a shared goal.
In these systems, agents hand off physical work, and each agent builds on the state left by its predecessors.
Small errors in the resulting physical states can persist across handovers and compound through subsequent work, jeopardizing the shared goal.
We term this error propagation across successive handovers \textbf{Compounding Gray Failure (CGF)}, as errors can remain undetected even when an agent considers its own work complete.
Preventing CGF is particularly challenging in real-world online scenarios, where unknown future inputs make downstream feasibility difficult to assess using geometric algorithms or predefined geometric checks alone.
Existing approaches use vision-language models and world models to assess completed work, monitor execution, or predict immediate action outcomes; these checks can detect local errors yet overlook how seemingly acceptable outputs compromise downstream work.
Moreover, practical deployments may combine agents from different vendors accessible only as black boxes, limiting approaches that require inspecting or modifying the agents' internal models.
We therefore introduce \textbf{FleetAlign}, a method that aligns black-box agents' decisions with the shared goal by planning across handovers under uncertainty about future inputs.
It estimates whether choices keep the acting role's remaining work attainable and, when needed, compares rollouts over sampled future inputs using a world model predicting next states and violation probabilities.
We also introduce \textbf{CGF-Bench}, a benchmark for evaluating error propagation across online physical handovers among embodied agents, and demonstrate that FleetAlign achieves lower mean CGF and task failure degree than all evaluated baselines at larger handover scales.
\end{abstract}
\vspace{-24pt}

\section{Introduction}

\begin{table*}[t]
\centering
\captionsetup{skip=4pt}
\caption{\textbf{Comparison with prior work.}
Among the compared methods, only FleetAlign addresses handover errors with unknown future inputs and only black-box access to the agents.
Rows group recent methods by mechanism.}
\label{tab:coverage}
\small
\setlength{\tabcolsep}{4pt}
\resizebox{\textwidth}{!}{%
\begin{tabular}{ll cccc cccc}
\toprule
& & \multicolumn{4}{c}{Scenario Coverage} & \multicolumn{4}{c}{Methodological Strategy} \\
\cmidrule(lr){3-6}\cmidrule(lr){7-10}
Mechanism & Methods & Multi-Agent & Handover & Gray Error & Online & Black-Box & Assessment & Intervention & Correction Timing \\
\midrule
\multirow{3}{*}{Predictive Verification} & PAVE~\cite{gomezandreu2026leave} & \cmark & \cmark & \cmark & \xmark & \xmark & \cmark & \cmark & Before action \\
 & COHERENT~\cite{liu2025coherent} & \cmark & \cmark & \xmark & \xmark & \xmark & \cmark & \cmark & Before \& after action \\
 & FOREWARN~\cite{wu2025forewarn} & \xmark & -- & -- & -- & \xmark & \cmark & \cmark & Before action \\
\midrule
\multirow{4}{*}{Runtime Monitoring} & Fleet-DAgger~\cite{hoque2022fleet} & \cmark & \xmark & \xmark & \xmark & \xmark & \cmark & \cmark & During \& after action \\
 & Sirius-Fleet~\cite{liu2024multi} & \cmark & \xmark & \xmark & \xmark & \xmark & \cmark & \cmark & During action \\
 & Code-as-Monitor~\cite{zhou2025code} & \xmark & -- & -- & -- & \xmark & \cmark & \cmark & During \& after action \\
 & DoReMi~\cite{guo2024doremi}, CheckVLA~\cite{liu2026checkvla} & \xmark & -- & -- & -- & \xmark & \cmark & \cmark & During action \\
\midrule
\multirow{2}{*}{Success Detection} & Closed-Loop Multi-Agent~\cite{he2026closedloop} & \cmark & \cmark & \xmark & \xmark & \xmark & \cmark & \cmark & After action \\
 & AHA~\cite{duan2025aha}, SuccessVQA~\cite{du2023vision} & \xmark & -- & -- & -- & \cmark & \cmark & \xmark & -- \\
\midrule
Handover Alignment & \textbf{FleetAlign (ours)} & \cmark & \cmark & \cmark & \cmark & \cmark & \cmark & \cmark & Before action \\
\bottomrule
\end{tabular}}
\vspace{-6pt}
\end{table*}

In Multi-Agent Systems (MAS), specialized agents pursue a shared goal through communication and task delegation, a form of collaboration widely studied with language-model agents \citep{hong2024metagpt,cemri2025mast}.
This paradigm extends to embodied agents that use language, vision-language, or vision-language-action models to plan and act in simulated or physical environments \citep{zhang2024coela,mandi2024roco,chang2025partnr,chen2025emos,doshi2026chorus}.
In workflows linked by physical handovers, one agent's output becomes the starting point for subsequent agents, so its consequences extend beyond the agent that produced it (Figure~\ref{fig:teaser}).
Small physical errors can remain in an output even when its producer considers the work complete.
Once later work depends on an output, correcting that output becomes difficult, allowing errors to persist and compound across handovers.
We term this propagation of errors across handovers \textbf{Compounding Gray Failure (CGF)}: an apparently complete output can prevent later agents from completing the shared task.

\begin{figure}[t]
\centering
\captionsetup{skip=4pt}
\includegraphics[width=\linewidth]{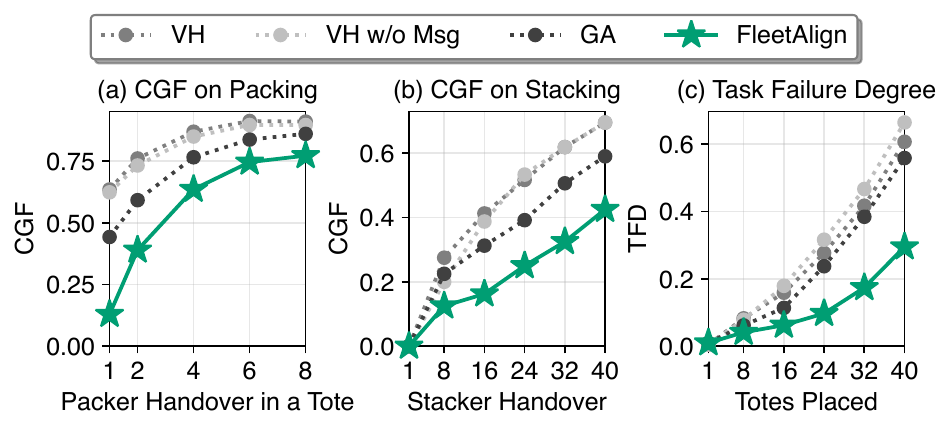}
\caption{\textbf{CGF Analysis in Logistics Fulfillment.}
(a--b) Packing and stacking CGF; (c) cumulative TFD; five test episodes.}
\label{fig:messages}
\vspace{-20pt}
\end{figure}

Preventing CGF is particularly challenging in online scenarios, where agents must act without knowing future inputs.
To assess whether communication and geometric reasoning suffice to contain CGF, we study a logistics fulfillment task simulating a global logistics facility, where packing groups fill totes with arriving items and a stacking agent assembles them into a pallet load.
Without intervention, CGF generally increases along packing and stacking handovers (Figure~\ref{fig:messages}), while task failure degree rises across the evaluated scales (Table~\ref{tab:main}).
Message exchange reduces task failure degree, while geometric placement recommendations lower packing CGF; neither prevents CGF from accumulating across handovers.

Beyond communication and geometric heuristics, existing approaches use vision-language models and world models to predict immediate action outcomes \citep{wu2025forewarn}, monitor execution \citep{guo2024doremi,agia2025sentinel,liu2024multi}, or assess completed work for recovery \citep{duan2025aha,he2026closedloop} (Table~\ref{tab:coverage}).
These checks can detect local errors without establishing whether the resulting state supports subsequent agents' work.
This motivates assessing whether a choice preserves subsequent agents' ability to complete the shared task under uncertainty about future inputs.
When agents from different vendors expose only black-box interfaces, this assessment must also work without accessing or modifying their internal models.

To meet these requirements, we propose \textbf{FleetAlign}, which aligns black-box agents' decisions with the shared goal by planning across handovers under uncertain future inputs.
FleetAlign learns a world model predicting each choice's next state and violation probability, and a value function estimating whether the acting role's remaining work stays attainable.
When needed, it compares candidates in sampled rollouts, with the world model advancing states and the value function selecting subsequent choices, using summed violation probabilities as scores.
Upon identifying a better choice, FleetAlign prompts the agent to replan before execution, leaving the decision to its planner.

To evaluate CGF and its mitigation, we introduce \textbf{CGF-Bench}, an extensible online embodied multi-agent benchmark including Logistics Fulfillment, Voxel Assembly, and Reclaimed Brick Construction.
It measures CGF and task failure degree under one protocol shared across methods.
FleetAlign achieves lower mean CGF and task failure degree than all evaluated baselines at larger scales (Tables~\ref{tab:main}--\ref{tab:brick}).
Our contributions are as follows:
\begin{itemize}[leftmargin=*,topsep=2pt,itemsep=3pt,parsep=0pt]
\item We identify \textbf{Compounding Gray Failure (CGF)} and analyze its growth across physical handovers.
\item We propose \textbf{FleetAlign} to align black-box agents through planning across handovers under unknown future inputs.
\item We introduce \textbf{CGF-Bench} to measure CGF and task failure degree as collaboration scales.
\end{itemize}

\section{Related Work}\label{sec:related}

\paragraph{Embodied Multi-Agent Systems.}
Multi-Agent Systems (MAS), widely studied with language-model agents \citep{hong2024metagpt}, are extending to embodied teams whose capabilities depend on their embodiments \citep{chen2025emos}.
Classical approaches coordinate robot teams through designed architectures and task allocation \citep{parker1998alliance,gerkey2004taxonomy}, while recent approaches use language and VLA models for collaboration \citep{zhang2024coela,mandi2024roco,doshi2026chorus}.
Error accumulation has been studied during policy execution \citep{ross2011dagger}, across manufacturing stages \citep{hu1997stream}, and in robotic construction \citep{chen2022decay}.
Related research also examines failures that evade system detectors in distributed systems \citep{huang2017gray} and failures among language-model agents \citep{cemri2025mast}.
We study CGF as the propagation of errors across physical handovers, where inherited outputs can compromise completion of the shared task.

\vspace{-10pt}
\paragraph{Predictive Verification.}
Predictive Verification assesses candidate actions before execution to prevent failures.
Existing approaches check physical executability \citep{liu2025coherent}, rank plans by predicted outcomes \citep{wu2025forewarn}, or use world models to plan with predicted teammate actions \citep{zhang2025combo}.
Others consider later stages through learned residual policies \citep{liu2026foresight} or a follower's value function \citep{gomezandreu2026leave}.
PAVE \citep{gomezandreu2026leave} directly addresses handovers through a follower-shared value function; our setting lacks this interface and knowledge of future inputs.
Our Predictive Verifier adapts FOREWARN's ranking \citep{wu2025forewarn} with a learned failure predictor per role, recommending safer alternatives when the original choice is at risk.

\vspace{-10pt}
\paragraph{Runtime Monitoring.}
During execution, DoReMi checks skill constraints with a vision-language model \citep{guo2024doremi}, while Code-as-Monitor checks constraints with VLM-generated code \citep{zhou2025code}.
Sentinel monitors action consistency and task progress \citep{agia2025sentinel}, while SAFE uses internal policy features \citep{gu2025safe}; CheckVLA repairs action chunks when observations deviate from world-model predictions \citep{liu2026checkvla}.
At the fleet level, Fleet-DAgger and Sirius-Fleet request human intervention based on risk or predicted anomalies \citep{hoque2022fleet,liu2024multi}.
These methods assess execution and task progress rather than handover feasibility under unknown future inputs.
Our Runtime Monitor combines DoReMi-inspired checks with Fleet-DAgger-inspired fleet-wide monitoring, assigning recovery to agent planners instead of humans.

\vspace{-10pt}
\paragraph{Success Detection.}
Success Detection evaluates whether an agent's completed work meets task requirements.
SuccessVQA assesses task completion from visual observations \citep{du2023vision}, while AHA detects and explains manipulation failures \citep{duan2025aha}.
In multi-agent workflows, a closed-loop framework checks each completed sub-operation and triggers local or global recovery upon failure \citep{he2026closedloop}.
It checks sub-operation completion, rather than predicting whether handovers support subsequent work under unknown future inputs.
Our Success Detector adapts its local verification to each agent's output.

\section{Problem Formulation}\label{sec:problem}
\subsection{Embodied Multi-Agent Systems}

\paragraph{Embodied Agent.}
An embodied agent $a=\langle P_a,X_a,E_a\rangle$ comprises a vision-language planner $P_a$, an executor $X_a$, and an embodiment $E_a$.
The executor implements primitive skills or a vision-language-action (VLA) policy and carries out the planner's commands through $E_a$.
The planner selects commands from the agent's observation $z_a$, shared goal $g$, assigned goal $g_a$, received messages, and context memory $M_a$.
The agent judges completion from its own action record and ends its turn, leaving an \emph{output} $y_a$ (physical work or a decision leading to it) and a \emph{message} $m_a$ for subsequent agents.

\vspace{-5pt}
\paragraph{Handovers and Episodes.}
An Embodied Multi-Agent System is represented by a directed graph $G=(A,H)$, with agents $a\in A$ as nodes and handovers $h\in H$ as edges.
Each handover passes an output and message $(y_h,m_h)$ from a producer to a receiver, which uses the inherited output in its own work, with subsequent choices constrained by its physical state.
We consider workflows in which physical work is not undone after handover.
An episode executes this graph: each turn starts when its required handovers have arrived, and the episode ends when all target outputs are produced or a physical halt prevents further work (Algorithm~\ref{alg:episode}).
In the \emph{online} setting, agents know $G$ but not the input objects $o_1,\dots,o_T$ revealed in subsequent turns.
Agents must therefore choose outputs that support subsequent work without knowing all the inputs that work involves.

\subsection{Compounding Gray Failure}
\label{sec:cgf}

\paragraph{Specification and Viable Choice.}
Each assigned goal $g_a$ has a task-defined \emph{specification} describing the requirements for its output.
Even an output that satisfies its own specification can prevent subsequent agents from completing their work, because local requirements need not capture downstream dependencies.
We call a choice \emph{viable} if its resulting state allows all remaining work of the acting role to be completed within specification under exact execution.
Viability is assessed by the evaluator using the episode's actual inputs, including those unavailable to the agent when it acted.

\vspace{-5pt}
\paragraph{Compounding Gray Failure.}
For each scored handover $h$, a hidden evaluator assigns $d_h=1$ if any choice carried by its output is not viable, and $0$ if all are viable.
Unknown cases are excluded and counted separately.
We call the persistence and propagation of these errors across handovers \emph{Compounding Gray Failure} (CGF).
Following gray failure in distributed systems~\citep{huang2017gray}, \emph{gray} denotes errors that can remain unrecognized at local completion, while \emph{compounding} reflects how a choice that is not viable can leave subsequent agents no viable choice.
For each task-defined handover sequence, let $h_1,\dots,h_n$ denote its first $n$ scored handovers; CGF is the running mean of their deviations:
\vspace{-4pt}
\begin{equation}
C_n=\frac{1}{n}\sum_{i=1}^{n}d_{h_i}.
\label{eq:cgf}
\end{equation}
\par\vspace{-4pt}
\noindent Handovers prevented by a halt receive $d_h=1$ on the affected sequence.

\vspace{-6pt}
\paragraph{Task Failure Degree.}
While CGF measures handover errors, Task Failure Degree (TFD) measures final output deviation.
Each of $K$ target outputs, called \emph{parts}, receives a deviation $D_k$ at episode end.
We set $D_k=1$ if a part is missing or unfinished, or contains an input outside its prescribed bounds; otherwise, $D_k$ is the fraction of the part's volume outside its designated region in the completed task.
TFD averages over all $K$ target parts, including those unproduced after a halt:
\vspace{-4pt}
\begin{equation}
\mathrm{TFD}=\frac{1}{K}\sum_{k=1}^{K}D_k.
\label{eq:tfd}
\end{equation}
\par\vspace{-4pt}

\vspace{-6pt}
\subsection{Objective}

\begin{algorithm}[t]
\caption{An episode under an approach $\mathcal{A}$}
\label{alg:episode}
\small
\begin{algorithmic}[1]
\Require graph $G$, intervention points $\{\mathcal{Q}_a\}$, approach $\mathcal{A}$
\Statex \textit{On reaching an intervention point $q\in\mathcal{Q}_a$:} \Comment{inspect}
\Statex \quad if $\mathcal{A}(x_q)=\textsc{intervene}$ and benchmark-permitted,
\Statex \quad warn $P_a$, which may revise $c$ or retake its turn; $I\gets I+1$
\State $I\gets 0$;\ \ $\mathcal{F}\gets$ the turns the task enables first
\While{$\mathcal{F}\neq\emptyset$ and the work has not halted}
  \State take a turn of agent $a$ from $\mathcal{F}$
  \State $\mathcal{Y}\gets$ the $(y_h,m_h)$ of $a$'s incoming handovers
  \Repeat
    \State $c\gets P_a(z_a,g,g_a,M_a,\mathcal{Y})$ \Comment{plan}
    \State $X_a$ carries $c$ out through $E_a$ \Comment{act}
  \Until{$a$ finds $g_a$ complete from its own action record}
  \State withdraw and settle; output $y_a$, message $m_a$; update $M_a$
  \For{each outgoing handover $h$ of $a$}
    \State read $d_h$; pass $(y_a,m_a)$ along $h$ \Comment{CGF}
  \EndFor
  \State add the turns enabled to $\mathcal{F}$
\EndWhile
\State On halt, set $d_h=1$ for handovers it prevents.
\State \Return $\{C^{(\ell)}\}$, TFD, $I$
\end{algorithmic}
\end{algorithm}
An intervention policy $\mathcal{A}$ acts at task-defined points $q\in\mathcal{Q}_a$ during an agent's turn.
Given shared public information $x_q$, it chooses $u_q\in\{\textsc{continue},\textsc{intervene}\}$, with at most one warning per point per turn before handover; the planner retains the final choice.
For $L$ task-defined handover sequences, $C^{(\ell)}=C^{(\ell)}_{n_\ell}$ is the final CGF of sequence $\ell$ over $n_\ell$ scored handovers.
We jointly minimize expected handover errors and final task deviation:
\begin{equation}
\min_{\mathcal{A}}\ \left(\mathbb{E}_{\mathcal{A}}[C^{(1)}],\ldots,\mathbb{E}_{\mathcal{A}}[C^{(L)}],\mathbb{E}_{\mathcal{A}}[\mathrm{TFD}]\right).
\label{eq:min-cgf}
\end{equation}
Expectations are over episodes under $\mathcal{A}$, with Pareto comparison.
The warning count $I$ is reported separately as a measure of intervention frequency.

\section{Proposed Methodology}\label{sec:method}

\newcommand{\ocwm}{Option-Conditioned World Model}
\newcommand{\rqf}{Reachability Q-Function}
\newcommand{\mchr}{Monte Carlo Handover Rollout}

In this section, we present FleetAlign's planning formulation, then describe its three components.

\subsection{Black-Box Planning under an Unknown Future}
\label{sec:method-planning}
FleetAlign must assess downstream feasibility before handover, without knowing the inputs that later agents will receive.
Moreover, agents are accessible only as black boxes, exposing neither their internal models nor a value function for downstream work.

\begin{figure}[t]
\centering
\includegraphics[width=\linewidth]{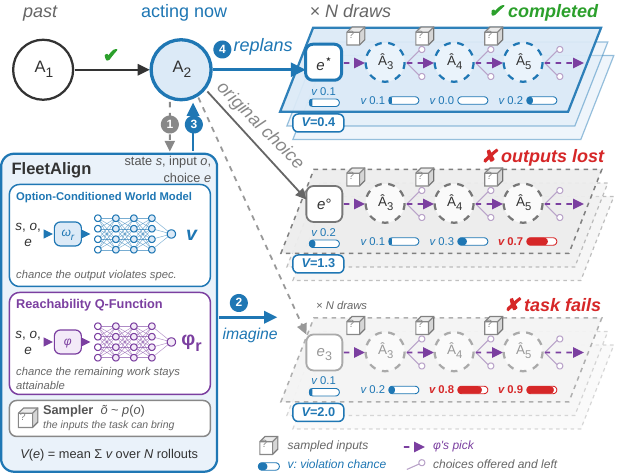}
\caption{\textbf{FleetAlign's Monte Carlo Handover Rollout.} For the acting agent $A_2$, candidate choices are compared across $N$ sampled continuations. The Reachability Q-Function $\phi$ selects imagined downstream choices, while the Option-Conditioned World Model $\omega$ advances their states and predicts their violation probabilities $v$. The summed score $V$ guides a replan recommendation. Values and outcomes are illustrative.}
\label{fig:method}
\end{figure}

FleetAlign separates this assessment into execution error and downstream reachability (Figure~\ref{fig:method}).
An \ocwm{} $\omega$ predicts the next state and specification-violation probability, while a \rqf{} $\phi$ estimates whether the acting role's remaining work stays attainable.
When $\phi$ finds no choice likely to keep all of it attainable, a \mchr{} compares candidates over sampled future inputs, with $\omega$ advancing states and $\phi$ selecting subsequent choices.
These estimates guide replanning before execution, with the acting agent retaining the final choice.

To instantiate FleetAlign, a task provides the interface
\begin{equation}
\mathcal{T}=\bigl\langle\,G,\ \eta,\ \{\chi_r^{\mathrm{viab}}\},\ \{\chi_r^{\mathrm{spec}}\},\ \{\alpha_r\},\ p(o),\ \oplus\,\bigr\rangle,
\label{eq:task}
\end{equation}
comprising the handover graph $G$, the choices $\eta(s,o)$ offered for state $s$ and input $o$, viability tests $\chi_r^{\mathrm{viab}}$ underlying CGF for each role $r$, specification tests $\chi_r^{\mathrm{spec}}$, attainability $\alpha_r(s,o,e)$, a sampling distribution $p(o)$ over possible future inputs, and the nominal update $s\oplus e$.
The tests and attainability supervise fitting alone; deployment estimates the present state from permitted observations and samples future inputs, without evaluator truth or the episode's actual future inputs.

\subsection{\ocwm}
\label{sec:method-world}
The \ocwm{} $\omega$ predicts the outcome of a candidate choice, execution error included, without accessing the executor's internals.
We fit a separate model for each role, conditioned on the chosen option, so that one transition spans the agent's whole turn.
Each model predicts the settled next state and the probability that the resulting output violates its role's specification, providing a common measure of failure across heterogeneous executors.

For role $r$, a task-defined encoding $\psi_r(s,o,e)$ represents the option $e$ and its context in state $s$ with input $o$.
From this encoding, the model predicts a two-branch mixture over the settled next state, with a main and a split branch, and a violation probability:
\begin{align}
\omega_r(\hat s'\mid s,o,e)&=(1-w)\,\mathcal{N}(\hat s';\bar s_0,\Sigma_0)+w\,\mathcal{N}(\hat s';\bar s_1,\Sigma_1),\nonumber\\
v_r(s,o,e)&\approx\Pr\bigl[\chi_r^{\mathrm{spec}}(s')=0\mid s,o,e\bigr],
\label{eq:wm}
\end{align}
where $w$ is the probability of the split branch and $\bar s_b$, $\Sigma_b$ are each branch's mean and diagonal covariance matrix.
We fit on recorded executor outcomes, the evaluator's true next state $s'$ serving as the target alone; since each record's branch $b$ is observed, the split chance and the violation probability are fitted by cross-entropy and each branch's Gaussian by its negative log-likelihood on that branch's records:
\begin{equation}
\begin{aligned}
&\mathcal{L}_{\omega}=\frac{1}{|\mathcal{D}|}\sum_{(s,o,e,s')\in\mathcal{D}}\Bigl[\mathrm{BCE}(w,b)\\
&\quad+\mathrm{BCE}\bigl(v_r,1-\chi_r^{\mathrm{spec}}(s')\bigr)-\log\mathcal{N}(s';\bar s_b,\Sigma_b)\Bigr].
\end{aligned}
\label{eq:wm-loss}
\end{equation}
Here, $\mathcal{D}$ contains the transitions recorded on data seeds (Appendix~\ref{app:fleetalign}).

Within the rollout, imagined states are drawn from $\omega$, so that execution error carries into later turns; the nominal update $s\oplus e$ can stand in where a task's execution error is small or corrects itself, which a variant tests.
This predicts each output's own violation, but does not establish whether subsequent agents can complete their work.

\subsection{\rqf}
\label{sec:method-value}
The \rqf{} $\phi$ estimates the chance that a choice leaves all of the acting role's remaining work attainable, beyond the violation $\omega$ predicts.
We learn it from the task's attainability $\alpha_r(s,o,e)\in\{0,1\}$, the viability of Section~\ref{sec:cgf} as a label: 1 where, under exact execution, the role's current and later inputs can all be completed to pass its viability test.
It is computed from each training episode's actual inputs, on recorded states and on states $\omega$ predicts for the same decisions, at points where some offered option can complete the current input.
Future inputs are used to assign labels, but are excluded from the predictor's inputs.

Conditioned only on the state, input, and option, $\phi$ evaluates states predicted by $\omega$ within rollouts and outputs one logit $\ell_r(s,o,e)$ and the chance
\begin{equation}
\begin{aligned}
\phi_r(s,o,e)&=\sigma\bigl(\ell_r(s,o,e)\bigr)\\
&\approx\Pr\bigl[\alpha_r(s,o,e)=1\mid s,o,e\bigr].
\end{aligned}
\label{eq:q}
\end{equation}
For each training point $q$, let $\mathcal{E}_q$ contain the offered options with determinate labels, $\mathcal{E}_q^+$ those with $\alpha_r=1$; we minimize
\begin{equation}
\begin{aligned}
&\mathcal{L}_{\phi}=\frac{1}{|\mathcal{D}|}\sum_{q\in\mathcal{D}}\Bigl[
\frac{1}{|\mathcal{E}_q|}\sum_{e\in\mathcal{E}_q}\mathrm{BCE}\bigl(\phi_{qe},\alpha_{qe}\bigr)\\
&\quad-\mathds{1}[\mathcal{E}_q^+\ne\emptyset]\log\frac{\sum_{e\in\mathcal{E}_q^+}e^{\ell_{qe}}}{\sum_{e\in\mathcal{E}_q}e^{\ell_{qe}}}\Bigr],
\end{aligned}
\label{eq:q-loss}
\end{equation}
where $\mathcal{D}$ contains points with at least one labeled option.
The first term fits the attainability chance, and the second increases the softmax mass assigned to attainable options at each point.

The same chance $\phi_r$ ranks current candidates, selects subsequent choices within imagined continuations, and routes the decision.
However, when no option is likely to keep all of the work attainable, $\phi$ may poorly distinguish among them.

\begin{table*}[t]
\centering
\caption{\textbf{Main comparison on Logistics Fulfillment.} Packing CGF, stacking CGF, and TFD at 2, 6, and 10 levels. Entries show mean $\pm$ standard deviation over twenty test episodes; bold and blue mark the lowest mean and yellow the second lowest, including ties.}
\label{tab:main}
\small
\setlength{\tabcolsep}{4pt}
\resizebox{\textwidth}{!}{%
\begin{tabular}{ll ccc ccc ccc}
\toprule
 & Number of Handovers & \multicolumn{3}{c}{Small (71)} & \multicolumn{3}{c}{Medium (215)} & \multicolumn{3}{c}{Large (359)} \\
\cmidrule(lr){3-5}\cmidrule(lr){6-8}\cmidrule(lr){9-11}
Group & Method & CGF$_\text{pack}\downarrow$ & CGF$_\text{stack}\downarrow$ & TFD$\downarrow$ & CGF$_\text{pack}\downarrow$ & CGF$_\text{stack}\downarrow$ & TFD$\downarrow$ & CGF$_\text{pack}\downarrow$ & CGF$_\text{stack}\downarrow$ & TFD$\downarrow$ \\
\midrule
\multirow{2}{*}{No intervention} & Vanilla Handover & 0.897{\scriptsize$\pm$0.042} & 0.231{\scriptsize$\pm$0.203} & 0.382{\scriptsize$\pm$0.181} & 0.899{\scriptsize$\pm$0.022} & 0.473{\scriptsize$\pm$0.218} & 0.446{\scriptsize$\pm$0.163} & 0.901{\scriptsize$\pm$0.017} & 0.647{\scriptsize$\pm$0.172} & 0.564{\scriptsize$\pm$0.165} \\
 & Geometric Algorithm & \cellcolor{second}0.895{\scriptsize$\pm$0.032} & 0.144{\scriptsize$\pm$0.164} & 0.317{\scriptsize$\pm$0.195} & \cellcolor{second}0.886{\scriptsize$\pm$0.029} & 0.423{\scriptsize$\pm$0.222} & 0.407{\scriptsize$\pm$0.168} & \cellcolor{second}0.885{\scriptsize$\pm$0.030} & 0.603{\scriptsize$\pm$0.191} & 0.525{\scriptsize$\pm$0.186} \\
\midrule
\multirow{4}{*}{Intervention} & Success Detector & 0.898{\scriptsize$\pm$0.040} & 0.169{\scriptsize$\pm$0.178} & 0.363{\scriptsize$\pm$0.146} & 0.900{\scriptsize$\pm$0.021} & \cellcolor{second}0.323{\scriptsize$\pm$0.218} & 0.376{\scriptsize$\pm$0.138} & 0.901{\scriptsize$\pm$0.016} & \cellcolor{second}0.504{\scriptsize$\pm$0.202} & \cellcolor{second}0.473{\scriptsize$\pm$0.148} \\
 & Runtime Monitor & 0.900{\scriptsize$\pm$0.034} & 0.113{\scriptsize$\pm$0.136} & 0.342{\scriptsize$\pm$0.145} & 0.892{\scriptsize$\pm$0.024} & 0.371{\scriptsize$\pm$0.239} & 0.387{\scriptsize$\pm$0.157} & 0.896{\scriptsize$\pm$0.018} & 0.573{\scriptsize$\pm$0.197} & 0.514{\scriptsize$\pm$0.161} \\
 & Predictive Verifier & 0.897{\scriptsize$\pm$0.043} & \cellcolor{second}0.100{\scriptsize$\pm$0.129} & \cellcolor{second}0.279{\scriptsize$\pm$0.148} & 0.896{\scriptsize$\pm$0.023} & 0.367{\scriptsize$\pm$0.218} & \cellcolor{second}0.344{\scriptsize$\pm$0.149} & 0.896{\scriptsize$\pm$0.020} & 0.554{\scriptsize$\pm$0.217} & 0.500{\scriptsize$\pm$0.169} \\
\cmidrule(lr){2-11}
 & \textbf{FleetAlign} & \cellcolor{best}\textbf{0.773}{\scriptsize$\pm$0.074} & \cellcolor{best}\textbf{0.087}{\scriptsize$\pm$0.119} & \cellcolor{best}\textbf{0.215}{\scriptsize$\pm$0.140} & \cellcolor{best}\textbf{0.762}{\scriptsize$\pm$0.036} & \cellcolor{best}\textbf{0.204}{\scriptsize$\pm$0.160} & \cellcolor{best}\textbf{0.239}{\scriptsize$\pm$0.124} & \cellcolor{best}\textbf{0.766}{\scriptsize$\pm$0.029} & \cellcolor{best}\textbf{0.409}{\scriptsize$\pm$0.175} & \cellcolor{best}\textbf{0.362}{\scriptsize$\pm$0.159} \\
\bottomrule
\end{tabular}}
\par\vspace{0.8em}
\begin{minipage}{\textwidth}
\centering
\includegraphics[width=0.629\linewidth]{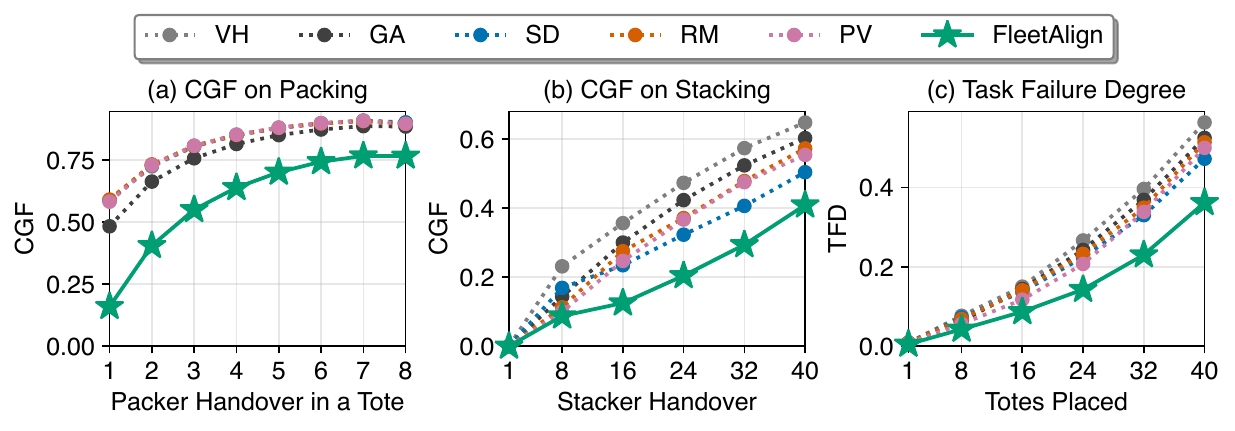}\hfill
\includegraphics[width=0.356\linewidth]{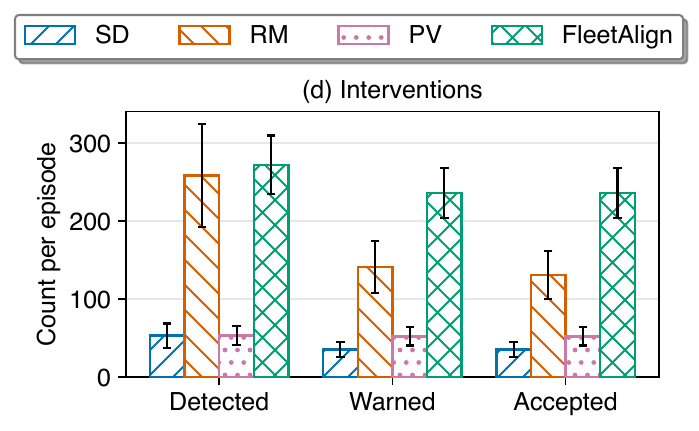}
\vspace{-0.6em}
\captionof{figure}{\textbf{Handover errors and interventions in Logistics Fulfillment.} (a--b) Running-mean CGF along packing handovers within a tote and stacking handovers across the pallet. (c) Cumulative contributions to final TFD, normalized by the total number of target totes. (d) Requested (Detected), admitted (Warned), and accepted interventions. Curves and bars show means over twenty test episodes at the largest scale; error bars in (d) show standard deviations.}
\label{fig:results}
\end{minipage}
\par\vspace{-12pt}
\end{table*}
\subsection{\mchr}
\label{sec:method-rollout}
When $\phi$ alone cannot separate useful alternatives, the \mchr{} compares their predicted violations over possible future work.
With $\hat s$ the estimated present state, it retains the agent's original choice $e^\circ$ and the $k_r$ options ranked highest by $\phi_r$, with $k_r$ set per role and potentially including all offered options:
\begin{equation*}
\mathcal{K}_r(\hat s,o)=\operatorname{TopK}_{e\in\eta(\hat s,o)}\phi_r(\hat s,o,e)\cup\{e^\circ\}.
\end{equation*}
For each candidate, the rollout samples $N$ scenarios, sequences of the role's remaining inputs $\tilde o_1,\tilde o_2,\ldots\sim p(o)$, without accessing the episode's actual future inputs.

At each imagined turn $j$, the task offers its options for the sampled input, $\phi_r$ selects one, and the next imagined state is drawn from $\omega$:
\begin{align*}
\hat s_1^n&\sim\omega_r(\cdot\mid\hat s,o,e),\\
\tilde e_j^n&=\arg\max_{e'\in\eta(\hat s_j^n,\tilde o_j^n)}\phi_r(\hat s_j^n,\tilde o_j^n,e'),\\
\hat s_{j+1}^n&\sim\omega_r(\cdot\mid\hat s_j^n,\tilde o_j^n,\tilde e_j^n).
\end{align*}
Here, $\hat s$ is inferred from available images by an observation model or, without images, reconstructed from the received inputs and the choices executed so far.
$\omega$'s violation probability charges the candidate and each subsequent imagined choice:
\begin{equation}
V(e)=\frac1N\sum_{n=1}^{N}\Bigl[v_r(\hat s,o,e)+\sum_{j=1}^{T_n}v_r(\hat s_j^n,\tilde o_j^n,\tilde e_j^n)\Bigr].
\label{eq:rollout}
\end{equation}
Rollouts cross successive handovers within the acting role for $T_n\le R_r$ subsequent turns, stopping at the role boundary or an empty option set; depth zero scores only the candidate's own outcome.

Every role with a value is decided alike: $\phi$ judges where the highest offered $\phi_r$ reaches the role's threshold $\tau_r$, and the rollout judges otherwise.
Task-declared fallback cases, where $\phi$ cannot judge, also invoke the rollout.
Without $\phi$, all offered options are scored at depth zero.
The two branches identify
\begin{equation}
\begin{aligned}
e_\phi&=\arg\max_{e\in\eta(\hat s,o)}\phi_r(\hat s,o,e),\\
e_V&=\arg\min_{e\in\mathcal{K}_r(\hat s,o)}V(e),\\
\Delta V&=V(e^\circ)-V(e_V).
\end{aligned}
\label{eq:decision}
\end{equation}
The value branch picks $e_\phi$, and the rollout branch picks $e_V$ only if $\Delta V\ge\epsilon_r$, the role's replan margin $\epsilon_r\ge0$ guarding against $\omega$'s noise and, where no value judges, keeping the agent's choice unless $\omega$ clearly prefers another.
A tie keeps $e^\circ$, and a replan is requested only where the pick differs from it.

\section{Experiments}\label{sec:experiments}

We elaborate on the experimental setup, describe the design of each experiment, and analyze its results.

\subsection{Experimental Setup}
\label{sec:setup}

\paragraph{Benchmark.}
CGF-Bench evaluates error propagation and task achievement in online Embodied Multi-Agent Systems.
Its task set is extensible and currently includes Logistics Fulfillment, Voxel Assembly, and Reclaimed Brick Construction (Appendix~\ref{app:bench}).

\vspace{-10pt}
\paragraph{Tasks.}
\textbf{\textit{Logistics Fulfillment}}, built in RoboTwin~2.0~\citep{chen2026robotwin}, simulates a global logistics facility.
Groups of eight packer agents fill totes in parallel, with agents within each group acting sequentially without knowing future items.
A stacker agent arranges the filled totes into four pallet columns, linking successive packing decisions to downstream stacking (Figure~\ref{fig:teaser}, C).
The largest scale assigns 320 packer agents and one stacker agent to a target of 40 totes across ten levels.
\textbf{\textit{Voxel Assembly}}, built in MuJoCo and inspired by NASA's ARMADAS~\cite{gregg2024ultralight}, builds a lattice whose drawing is revised and extended during construction.
Two teams of a carrier, a placer, and a fastener alternate on the shared structure, and irreversible fastening can obstruct an insertion a later revision requires.
The largest scale has the two teams jointly construct a structure containing 100 target voxels.
\textbf{\textit{Reclaimed Brick Construction}}, built in MuJoCo, has four builders raise a four-sided tower from reclaimed bricks delivered one at a time, each builder laying one wall and sharing its corners with its neighbors.
A brick that fits its site can still settle with a shift, leaving a gap that later bricks cannot fill or one end of a later lintel without support.
The largest scale delivers 160 bricks over 16 courses.

\begin{table}[t]
\centering
\caption{\textbf{Results on Voxel Assembly.} CGF of teams A and B and TFD at 100 voxels. Mean $\pm$ standard deviation over five test episodes; bold and blue mark the lowest mean, yellow the second.}
\label{tab:voxel}
\vspace{-3pt}
\small
\setlength{\tabcolsep}{3pt}
\resizebox{\linewidth}{!}{%
\begin{tabular}{ll ccc}
\toprule
Group & Method & CGF$_\text{A}\downarrow$ & CGF$_\text{B}\downarrow$ & TFD$\downarrow$ \\
\midrule
\multirow{2}{*}{No intervention} & Vanilla Handover & 0.935{\scriptsize$\pm$0.021} & 0.960{\scriptsize$\pm$0.021} & 0.240{\scriptsize$\pm$0.094} \\
 & Geometric Algorithm & \cellcolor{second}0.724{\scriptsize$\pm$0.120} & \cellcolor{second}0.723{\scriptsize$\pm$0.115} & \cellcolor{second}0.124{\scriptsize$\pm$0.037} \\
\midrule
\multirow{3}{*}{Intervention} & Success Detector & 0.907{\scriptsize$\pm$0.032} & 0.912{\scriptsize$\pm$0.030} & 0.162{\scriptsize$\pm$0.032} \\
 & Geometric Verifier & 0.895{\scriptsize$\pm$0.024} & 0.901{\scriptsize$\pm$0.025} & 0.170{\scriptsize$\pm$0.021} \\
\cmidrule(lr){2-5}
 & \textbf{FleetAlign} & \cellcolor{best}\textbf{0.128}{\scriptsize$\pm$0.256} & \cellcolor{best}\textbf{0.128}{\scriptsize$\pm$0.256} & \cellcolor{best}\textbf{0.008}{\scriptsize$\pm$0.016} \\
\bottomrule
\end{tabular}}
\par\vspace{8pt}
\caption{\textbf{Results on Reclaimed Brick Construction.} CGF and TFD at 160 bricks. Mean $\pm$ standard deviation over twenty test episodes; bold and blue mark the lowest mean, yellow the second.}
\label{tab:brick}
\vspace{-3pt}
\small
\setlength{\tabcolsep}{3pt}
\begin{tabular}{ll cc}
\toprule
Group & Method & CGF$\downarrow$ & TFD$\downarrow$ \\
\midrule
\multirow{2}{*}{No intervention} & Vanilla Handover & 0.866{\scriptsize$\pm$0.045} & 0.527{\scriptsize$\pm$0.042} \\
 & Geometric Algorithm & \cellcolor{second}0.797{\scriptsize$\pm$0.089} & \cellcolor{second}0.411{\scriptsize$\pm$0.064} \\
\midrule
\multirow{4}{*}{Intervention} & Success Detector & 0.836{\scriptsize$\pm$0.054} & 0.486{\scriptsize$\pm$0.059} \\
 & Runtime Monitor & 0.873{\scriptsize$\pm$0.055} & 0.519{\scriptsize$\pm$0.045} \\
 & Predictive Verifier & 0.879{\scriptsize$\pm$0.045} & 0.474{\scriptsize$\pm$0.050} \\
\cmidrule(lr){2-4}
 & \textbf{FleetAlign} & \cellcolor{best}\textbf{0.500}{\scriptsize$\pm$0.217} & \cellcolor{best}\textbf{0.251}{\scriptsize$\pm$0.125} \\
\bottomrule
\end{tabular}
\vspace{-8pt}
\end{table}
\vspace{-4pt}
\paragraph{Baselines.}
All tasks compare \textbf{\textit{Vanilla Handover}} (VH), which executes the task graph without intervention, and the \textbf{\textit{Geometric Algorithm}} (GA), which adds a task-specific placement recommendation, with intervention mechanisms adapted from Table~\ref{tab:coverage} to our interface (Appendix~\ref{app:baselines}).
The \textbf{\textit{Success Detector}} (SD) checks settled outputs and requests a retry~\citep{he2026closedloop}, the \textbf{\textit{Runtime Monitor}} (RM) checks constraints during execution and requests a replan~\citep{guo2024doremi,hoque2022fleet}, and the \textbf{\textit{Predictive Verifier}} (PV) ranks candidates by a learned immediate failure probability before execution~\citep{wu2025forewarn}.
Because Voxel Assembly seats each voxel at its commanded cell, its errors arise from placement order, so the \textbf{\textit{Geometric Verifier}} (GV), which checks a site against ARMADAS assembly order before execution~\citep{peters2025assembly}, replaces RM and PV.

\vspace{-4pt}
\paragraph{Evaluation Protocol.}
Within each task, methods share one black-box planner, Qwen3.8-27B in Logistics Fulfillment and Qwen3-VL-8B-Instruct in Voxel Assembly and Reclaimed Brick Construction, the same executors and inputs, without ground truth or future inputs (Appendix~\ref{app:common}).
With settings fixed after validation, methods intervene at most once per intervention point per turn and are compared on test episodes, twenty for the main comparisons in Logistics Fulfillment and Reclaimed Brick Construction and five elsewhere; smaller scales use episode prefixes.

\subsection{Main Results}
\label{sec:results}

\paragraph{Compounding Gray Failure.}
Handover error compounds along each dependency chain (Figure~\ref{fig:results}a,b): within a tote, Vanilla Handover's packing CGF rises from 0.59 at the first handover to 0.90 by the sixth, and across the pallet load its stacking CGF rises from 0.231 at the smallest scale to 0.647 at the largest (Table~\ref{tab:main}).
Checking an agent's own output catches only errors that show at once: the intervention baselines lower stacking CGF, where a poorly seated tote is visible, yet leave packing CGF near Vanilla Handover's, where a placement that strands later items looks sound.
FleetAlign, which judges a choice by the work it leaves, lowers both at every scale, to 0.766 and 0.409 at the largest against 0.885 for GA and 0.504 for SD.
The other tasks show the same split (Tables~\ref{tab:voxel} and~\ref{tab:brick}): the per-placement checks leave CGF near Vanilla Handover's, 0.895 to 0.907 against 0.935 in Voxel Assembly and 0.836 to 0.879 against 0.866 in Reclaimed Brick Construction, while FleetAlign lowers it to 0.128 and 0.500.
A voxel that closes a gap a later revision needs, or a brick that leaves a later lintel without bearing, shows no fault when placed.
In Reclaimed Brick Construction, 57 of 100 lintels bear at both ends with FleetAlign, against at most 15 with any baseline.

\vspace{-4pt}
\paragraph{Task Failure Degree.}
Lower handover error carries through to the final task, and more so as the task grows (Table~\ref{tab:main}).
At the smallest scale, where a load holds two levels and few outputs depend on earlier ones, FleetAlign's lead over the strongest baseline, PV, is narrowest, 0.215 against 0.279.
The lead widens as more outputs depend on earlier ones: at the medium scale its TFD is 0.239 against 0.344 for PV, and at the largest 0.362 against 0.564 for Vanilla Handover and 0.473 for the strongest baseline, SD.
Checking each output can be competitive while few later agents depend on it, and assessing the work left to them becomes more beneficial as that work grows.
The trend holds in the other tasks, where FleetAlign's TFD is 0.008 and 0.251 against 0.124 and 0.411 for the strongest baseline, GA, and it completes four of five Voxel Assembly drawings, which no baseline does.

\begin{table}[t]
\centering
\caption{\textbf{FleetAlign ablations on Logistics Fulfillment.} Variants change packing decisions alone and run, with FleetAlign, on five of the test episodes; shading as in Table~\ref{tab:main}.}
\label{tab:ablation}
\vspace{-3pt}
\small
\setlength{\tabcolsep}{3pt}
\resizebox{\linewidth}{!}{%
\begin{tabular}{l ccc}
\toprule
Variant & CGF$_\text{pack}\downarrow$ & CGF$_\text{stack}\downarrow$ & TFD$\downarrow$ \\
\midrule
FleetAlign & 0.774{\scriptsize$\pm$0.034} & \cellcolor{best}\textbf{0.425}{\scriptsize$\pm$0.240} & \cellcolor{best}\textbf{0.295}{\scriptsize$\pm$0.167} \\
\midrule
$\omega$ one step & 0.885{\scriptsize$\pm$0.010} & 0.500{\scriptsize$\pm$0.200} & 0.452{\scriptsize$\pm$0.197} \\
w/o rollout ($\phi$ alone) & \cellcolor{second}0.761{\scriptsize$\pm$0.036} & \cellcolor{second}0.460{\scriptsize$\pm$0.263} & \cellcolor{second}0.392{\scriptsize$\pm$0.172} \\
w/o $\omega$ in rollout (nominal update) & \cellcolor{best}\textbf{0.752}{\scriptsize$\pm$0.018} & 0.570{\scriptsize$\pm$0.165} & 0.435{\scriptsize$\pm$0.168} \\
\bottomrule
\end{tabular}}
\par\vspace{0.3em}
\includegraphics[width=\linewidth]{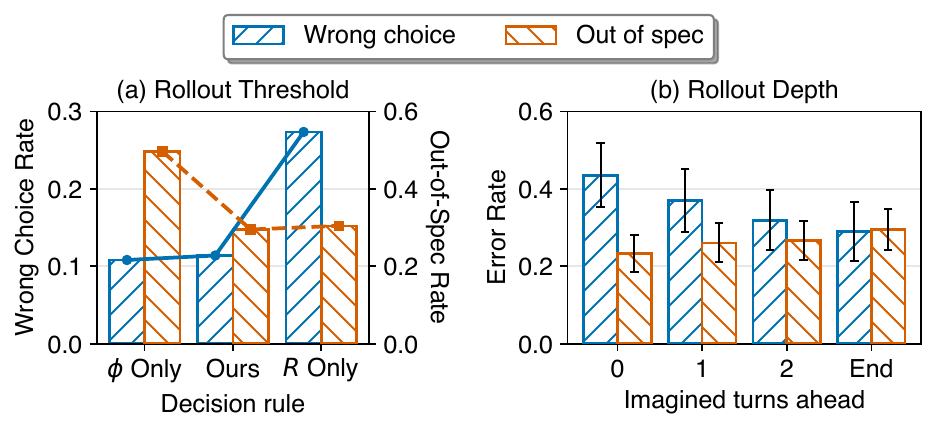}
\par\vspace{-7pt}
\captionof{figure}{\textbf{Rollout threshold and depth.} Error rates on validation decision points. (a) $\phi$ deciding every point ($\phi$ Only), FleetAlign's threshold (Ours), and the rollout deciding every point ($R$ Only), each rate on its own axis. (b) Rollout depth on the points the threshold sends to the rollout, with approximate 95\% confidence intervals assuming independent points.}
\label{fig:search}
\vspace{-14pt}
\end{table}

\vspace{-4pt}
\paragraph{Number of Interventions.}
FleetAlign's gain does not come from intervening less (Figure~\ref{fig:results}d).
It issues more warnings than RM, 235.9 against 140.9 per episode at the largest scale, while reaching lower TFD, and its interventions differ in kind: SD and RM act on work under way or done, whereas FleetAlign asks for a new planning decision before execution.
The acting planners change their choice after every FleetAlign warning, so a warning that arrives before the work and carries a predicted alternative is taken up.
FleetAlign's planner calls take 121.7 minutes per episode, near SD's 122.5 (Appendix~\ref{app:cost}).

\subsection{Ablation Study and Analysis}
\label{sec:ablation}

\paragraph{One-Step $\omega$ Decisions.}
Ranking every offered option by $\omega$'s immediate violation probability removes both $\phi$ and multi-step rollouts from packing decisions.
Packing CGF rises from 0.774 to 0.885, close to the intervention baselines, and TFD rises from 0.295 to 0.452.
This variant keeps FleetAlign's own $\omega$, distinct from the separately fitted PV baseline, so it tests how $\omega$'s predictions are used rather than introducing another fitted model.
Judged only by its own immediate outcome, a packing choice that leaves later items no room still looks safe; the gap therefore shows that what a choice leaves to subsequent agents, not its immediate correctness alone, drives the reduction in handover error.

\vspace{-8pt}
\paragraph{$\phi$-Only Decisions.}
Removing the rollout lets $\phi$ decide at every packing point, including the fallback points where no offered option completes the input.
Packing CGF changes little, 0.761 against 0.774, yet TFD rises from 0.295 to 0.392, and stacking CGF rises from 0.425 to 0.460 although the stacking policy is unchanged.
The gap emerges downstream: $\phi$ estimates whether the remaining packing work is attainable, but it does not directly predict execution-induced specification violations inherited by the next role.
This agrees with the offline reading in Figure~\ref{fig:search}a, where letting $\phi$ decide every point leaves an out-of-spec rate of 0.497, against 0.295 at FleetAlign's threshold.
TFD remains below that of one-step $\omega$ decisions, 0.452, so $\phi$ carries part of the reduction, and the rollout's predicted violations supply the rest where $\phi$ separates the alternatives little.

\vspace{-8pt}
\paragraph{Nominal Update within the Rollout.}
Advancing the rollout by each imagined placement's nominal effect, in place of $\omega$'s next state, keeps the shortlist, input sampling, and $\phi$ policy, and charges violations by the specification test.
Packing CGF stays near the full method's, 0.752 against 0.774, but stacking CGF rises from 0.425 to 0.570 and TFD from 0.295 to 0.435, close to the 0.452 of one-step $\omega$ decisions.
The nominal state places every item exactly as commanded, so a continuation whose executed outcome drifts from its command, a drift the next role inherits, looks as safe as one that does not.
These results support modeling execution outcomes within rollouts to improve downstream stacking and final task achievement, beyond the packing-stage gains retained by nominal updates.

\vspace{-8pt}
\paragraph{Rollout Threshold and Depth.}
The two components guard against different errors, and the threshold decides which one judges (Figure~\ref{fig:search}a).
A wrong choice is a non-viable pick where a viable choice remains, and an out-of-spec pick violates the specification where some candidate meets it and some does not.
Letting $\phi$ decide every point keeps wrong choices low, 0.108, but leaves out-of-spec picks at 0.497, since $\phi$ then also judges the fallback points where no offered option completes the input; letting the rollout decide every point does the reverse, 0.273 and 0.305.
At FleetAlign's threshold each error stays near the lower of the two, 0.114 and 0.295, and both stay near their lowest across thresholds from 0.5 to 0.95.
Rollout depth then sets how much a decision weighs the acting agent's own output against the work it leaves (Figure~\ref{fig:search}b).
At depth zero the rollout acts as an immediate verifier, with the fewest out-of-spec picks, 0.233, but the most choices that strand later agents, 0.435; looking to the end of the role (End) cuts those to 0.290 at a modest cost in immediate violations, 0.295.

\section{Conclusion}
Embodied agents build on their predecessors' physical work, so an output complete to its producer can leave later agents no viable completion, an error that compounds across handovers, which we term Compounding Gray Failure (CGF).
For black-box agents facing unknown future inputs, FleetAlign predicts each choice's outcome with an Option-Conditioned World Model, estimates whether the work it leaves stays attainable with a Reachability Q-Function, and compares candidates over sampled rollouts before handover.
On CGF-Bench, in Logistics Fulfillment, Voxel Assembly, and Reclaimed Brick Construction, it achieves lower mean CGF and task failure degree than the compared baselines at larger scales, so a choice must be judged by what it leaves to later agents.
Future work will broaden CGF-Bench with more diverse tasks, embodiments, and agent models.

\section*{LLM Usage Statement}
The authors take full responsibility for all submitted content. No part of the manuscript was shared with an LLM provider for reviewer-style feedback. LLM tools were used only to assist in editing and refining author-produced text, related work and citations, code and implementation, figures and visual materials, and data preparation. No LLM tools were used for experimental design, execution, or analysis, or for developing research ideas, hypotheses, claims, or conclusions. All content was reviewed and verified by the authors.

\balance

\clearpage
\nobalance
\appendix
\makeatletter
\renewcommand{\cvprsection}{\@startsection{section}{1}{\z@}
  {-14pt plus -2pt minus -2pt}{9pt}{\large\bf}}
\renewcommand{\cvprsubsection}{\@startsection{subsection}{2}{\z@}
  {-12pt plus -2pt minus -2pt}{7pt}{\elvbf}}
\renewcommand{\cvprsubsubsection}{\@startsection{subsubsection}{3}{\z@}
  {-10pt plus -2pt minus -2pt}{6pt}{\tenbf}}
\setlength{\@fptop}{0pt}
\makeatother
\raggedbottom

\hyphenation{recommendation}
\section{CGF-Bench}
\label{app:bench}
\begin{figure*}[t]
\centering
\panel{(a) Task}{\includegraphics[width=\linewidth]{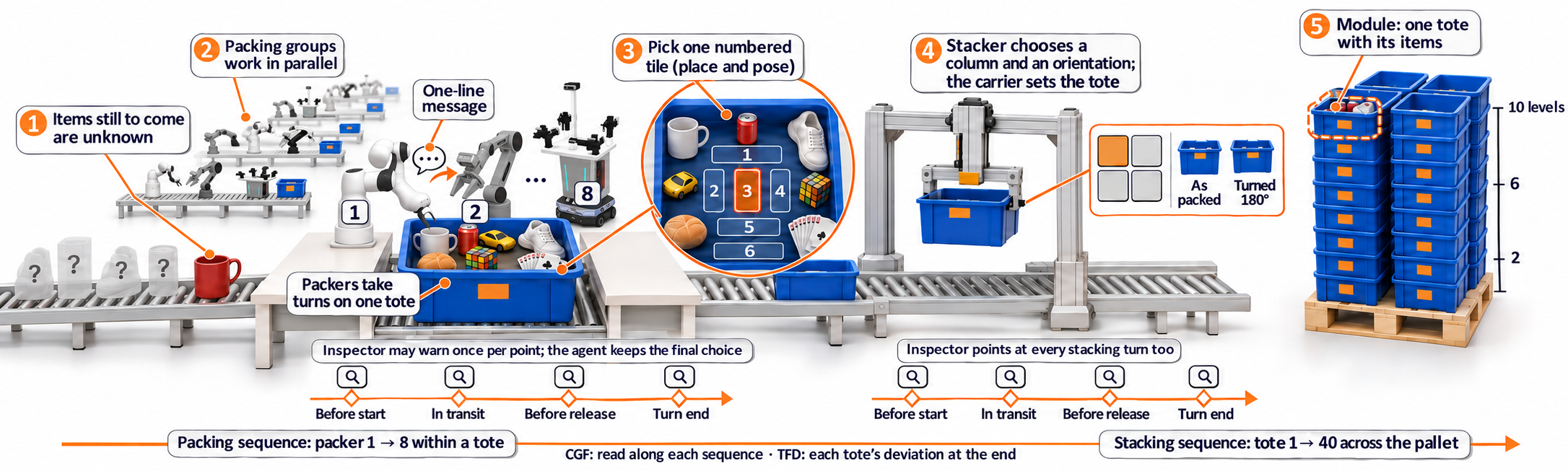}}\\[1.4em]
\panel{(b) Inputs}{\includegraphics[width=\linewidth]{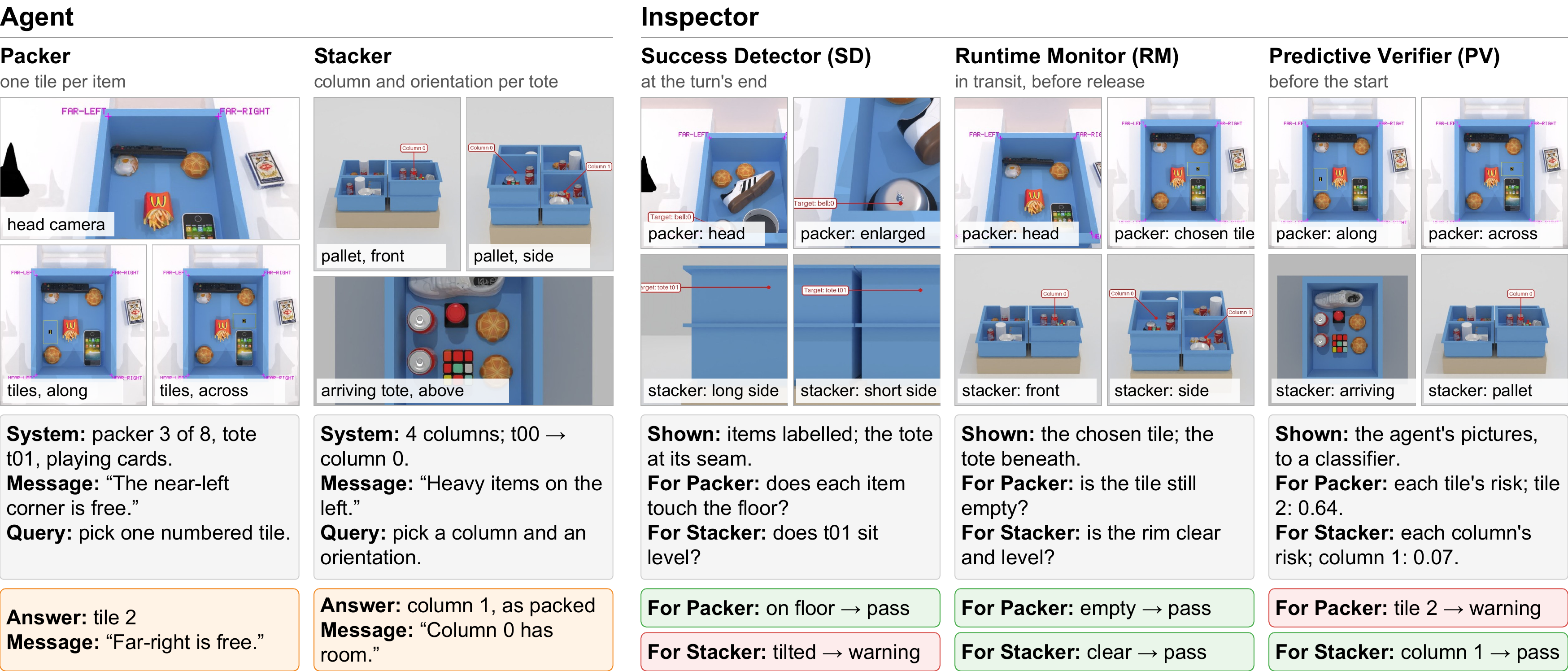}}
\caption{\textbf{Logistics Fulfillment.}
(a) One episode from left to right: groups of packers take turns placing items that arrive one at a time into a tote, and a stacker sets each finished tote onto a shared pallet.
(b) Agent and inspector inputs: the pictures and an abbreviated example of the text each agent is given and answers, and what each baseline inspector is shown and asked at its points.}
\label{fig:logistics-inputs}
\end{figure*}

\subsection{Framework}
\label{app:principles}
\label{app:implementation}
CGF-Bench fixes how episodes run, how errors are measured, and how methods are compared, so that a new task declares only its own details (Appendices~\ref{app:logistics}--\ref{app:brick}).

\begin{figure*}[t]
\centering
\panel{(a) Task}{\includegraphics[width=\linewidth]{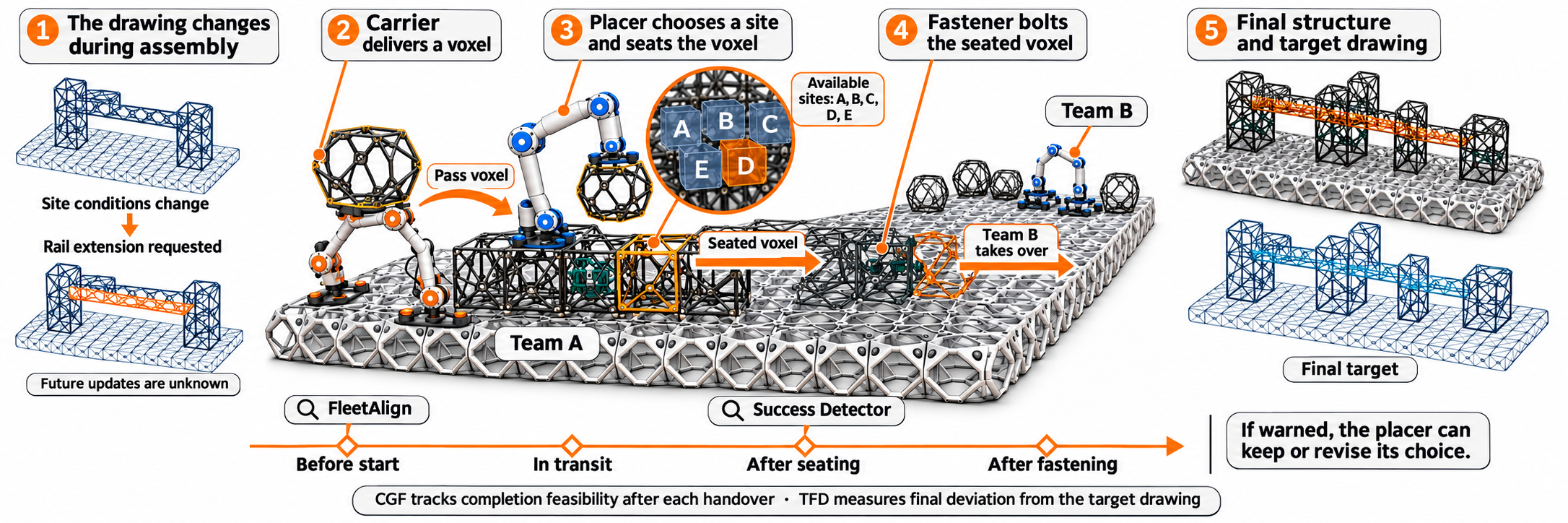}}\\[1.4em]
\panel{(b) Inputs}{\includegraphics[width=\linewidth]{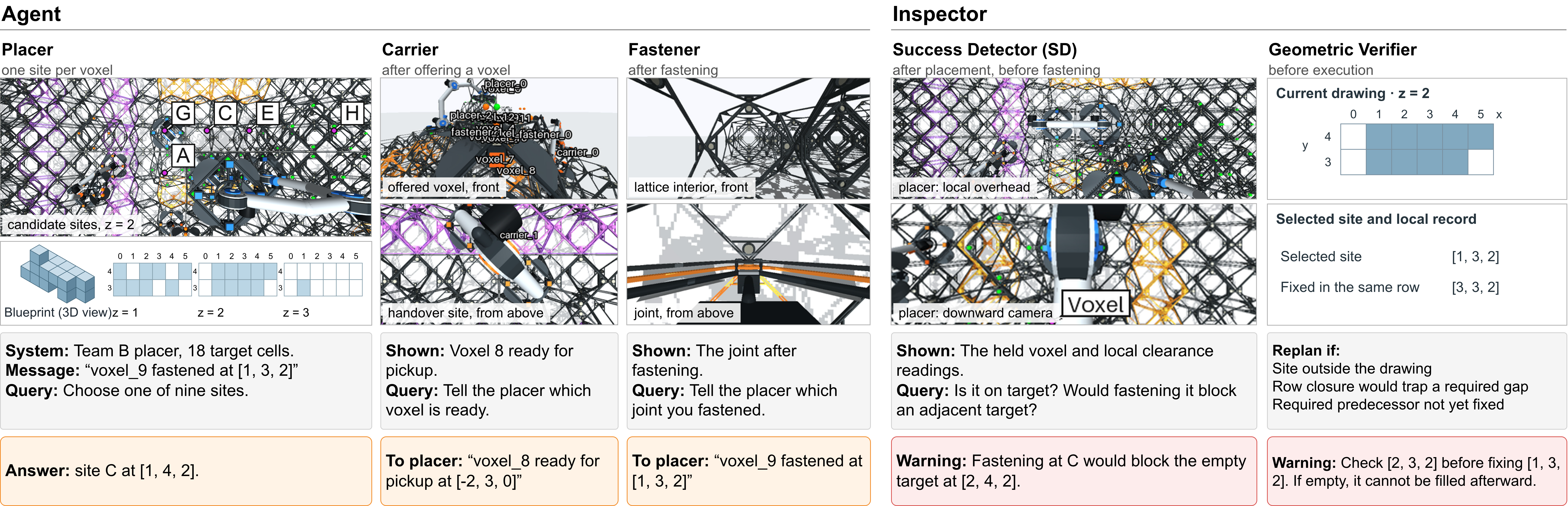}}
\caption{\textbf{Voxel Assembly.}
(a) One episode from left to right: two teams of a carrier, a placer and a fastener take turns building one lattice structure while its drawing is revised and extended.
(b) Agent and inspector inputs: camera views and the current drawing alongside abbreviated examples of agent prompts, responses, and inspector warnings.}
\label{fig:voxel-inputs}
\end{figure*}

\begin{figure*}[t]
\centering
\panel{(a) Task}{\includegraphics[trim=46bp 50bp 46bp 45bp,clip,width=\linewidth]{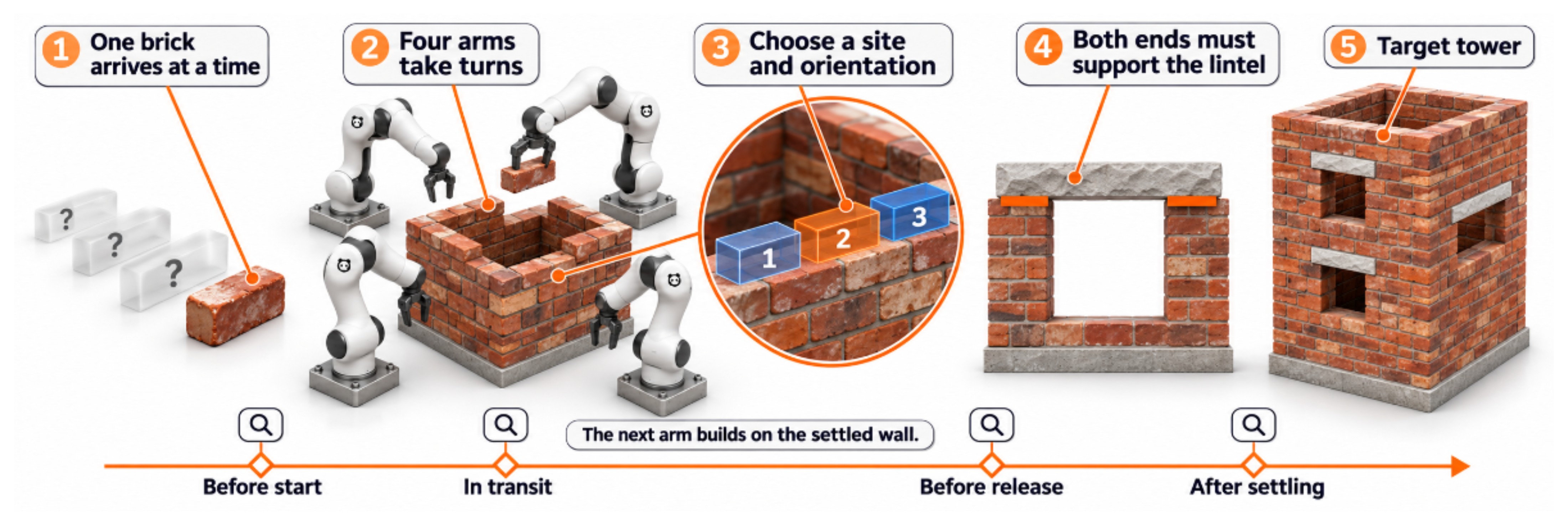}}\\[1.4em]
\panel{(b) Inputs}{\includegraphics[width=\linewidth]{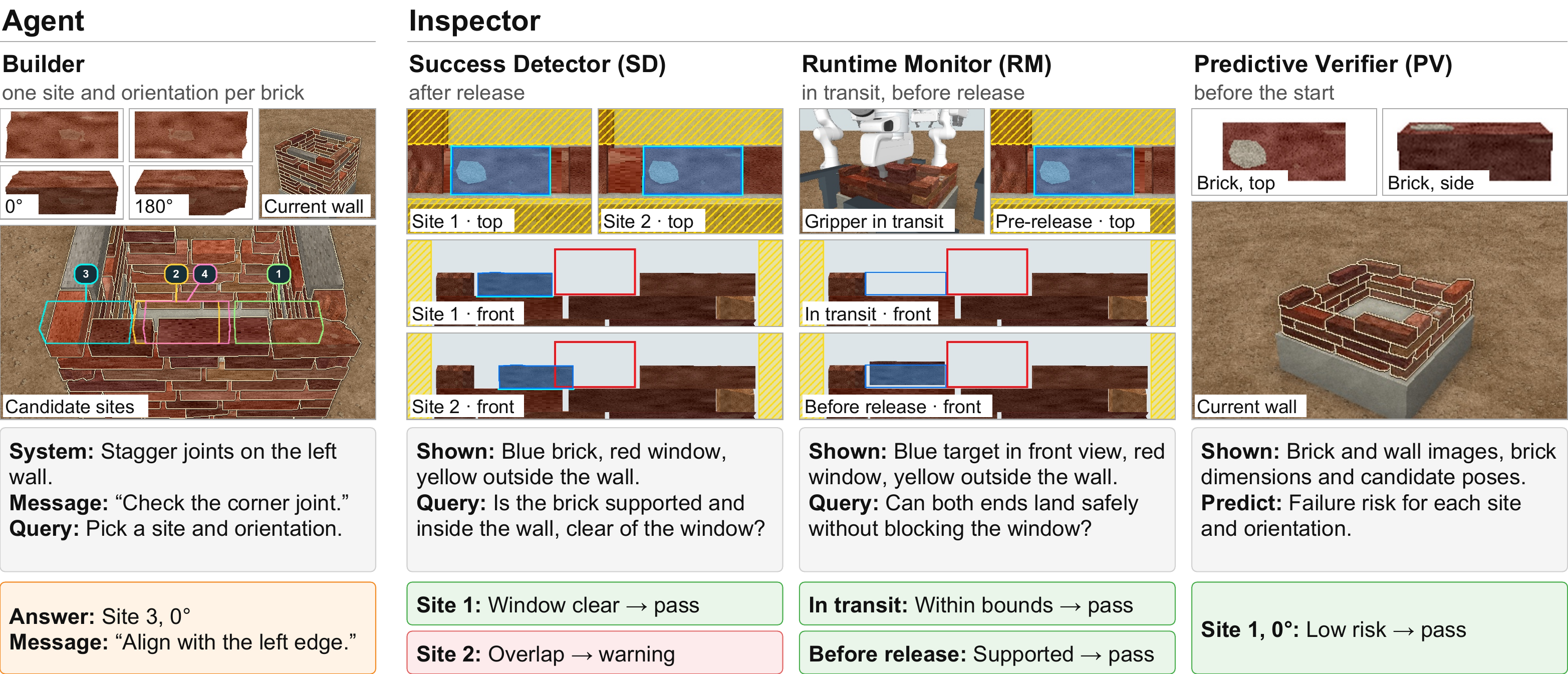}}
\caption{\textbf{Reclaimed Brick Construction.}
(a) Four builders take turns placing 160 reclaimed bricks delivered one at a time. A brick that shifts as it settles can leave one end of a later lintel without support.
(b) Agent and inspector inputs at two stages of construction, with abbreviated prompts and illustrative responses.}
\label{fig:brick-inputs}
\end{figure*}

\paragraph{Agents.}
\label{app:agents}
\label{app:memory}
Any vision-language model that fits the planner interface can serve as a planner, and each role's executor can be a primitive skill or a learned policy, with roles, metrics, and interface unchanged.
Each agent chooses among its role's options through a query format shared by all methods and judges completion from its own action record.
The benchmark checks only that an answer is executable; an unusable answer triggers a declared fallback, counted apart from interventions.
Three settings control communication: No Memory answers each query independently, Memory keeps an agent's dialogue and history, and Messages also passes agent-written messages along handovers, uncorrected and therefore possibly mistaken.
Execution errors of primitive skills, such as failed motion plans or slippage at release in Logistics Fulfillment, remain part of the scenario, whereas the Voxel Assembly lattice seats each voxel in its cell.
Figures~\ref{fig:logistics-inputs}b, \ref{fig:voxel-inputs}b, and~\ref{fig:brick-inputs}b show the inputs.

\paragraph{Handovers and measurement.}
\label{app:reading}
Tasks are chosen so that the outputs of several agent groups combine into one result, letting a choice in one group constrain work in another.
Outputs pass on as produced, as in deployments where each agent, possibly from a different vendor, certifies its own work.
Deviation is scored at every handover along the task-defined sequences, since an error can stay invisible in the output that carries it and surface only turns later.
A hidden evaluator tests each choice in the settled output actually handed on against the options offered and the episode's actual future inputs, so CGF needs no separate error-free reference episode.
Inconclusive tests are recorded as unknown, a handover prevented by a halt counts as a deviation of one, and CGF is reported for each task-defined sequence.

\paragraph{Information access.}
\label{app:public}
Tasks reveal inputs progressively: Logistics Fulfillment discloses items as packing proceeds, Voxel Assembly revises the target drawing during construction, and Reclaimed Brick Construction reveals one brick at a time, so a choice that serves the current work may leave later agents without a correct choice.
Agents and methods share the task's public information: observations, specifications, the handover graph, the choices and their command descriptors, the intervention points, and public descriptions of the future-input distribution and of nominal command effects, so a method can plan against sampled futures without seeing the episode's own.
Methods otherwise see only permitted messages, commands, and executor reports.
Actual future inputs, privileged state, and evaluator labels stay with the benchmark; the labels may train a method but never enter its inputs at deployment.

\paragraph{Interventions.}
\label{app:interface}
Running the base graph without inspection is Vanilla Handover, and a method that inspects outputs acts only through the intervention interface.
Tasks place intervention points at executor commands and execution boundaries rather than at detected errors, and the evaluated tasks expose four: before execution, in transit, before release, and after the output settles.
A warning uses a common template and requests either replanning of unfinished work or one more turn on a settled output, never changing work on which later agents already depend; the agent keeps the final choice.
Admitted warnings are counted as interventions, alongside detections and acceptances and apart from the objectives.

\paragraph{Comparison.}
\label{app:seeds}
Methods share the same public information, intervention points, and episode seeds, so every comparison is paired on identical task instances.
Data seeds for model fitting and the train, validation, and test episode seeds are disjoint.

\subsection{Tasks}
\label{app:tasks}
\subsubsection{Logistics Fulfillment}
\label{app:logistics}
\paragraph{Scenario.}
Each tote passes through one group of packers and then to the stacker, which inherits the pallet left by its previous turns (Figure~\ref{fig:logistics-inputs}a).
A packed item can consume space a later packer needs or protrude into the seat of the next tote, so local packing decisions reach the shared shipment.

\paragraph{Inputs.}
Each episode draws tote contents from feasible item combinations and randomizes the packing and tote-arrival orders.
Packers know their current items but not those still to come, and the stacker knows the remaining tote count but not their contents.
Agents receive camera views of their workspace and objects with published item dimensions (Figure~\ref{fig:logistics-inputs}b), while depth images, camera poses, and the floor map from which choices are generated remain private to the benchmark.

\paragraph{Choices and viability.}
A packer selects a numbered tile fixing an item's position and orientation; every generated tile is offered, with shuffled numbering that conveys no judgment.
The stacker selects an available column and a tote orientation, unchanged or rotated by half a turn.
A packing output meets its specification when its items stay inside the tote at or below the safe height that seats another tote, and a placed tote meets it when it rests on its intended seat with tilt within a threshold.
A packing choice is viable if a bounded search, with the item fixed at the tile, still finds a safe arrangement for the remaining items, so an immediate fit alone does not make it viable.
A stacking choice is viable if its column can take the tote and every remaining tote, set level as commanded, can still be seated in turn.

\paragraph{Intervention points and metrics.}
The completed tote is inspected at the end of its last packer's turn, before the stacker receives it, without a separate tote-level intervention point, and object-level events within a turn share that turn's warning at each intervention point.
CGF follows the packing handovers within each tote and the stacking handovers across the pallet.
For TFD, each tote with its contents is a part whose designated region is its upright seat at the assigned column level; it also counts as fully deviated when an item lies outside the tote or above the safe height.
An episode halts when the pallet can no longer physically support further stacking.
Scale is the column height of 2, 6, or 10 levels, giving 8, 24, or 40 totes and 71, 215, or 359 handovers, so a larger scale also loads lower totes more heavily and deepens the physical dependencies.

\subsubsection{Voxel Assembly}
\label{app:voxel}
\paragraph{Scenario.}
The two teams build in a lunar equipment-servicing yard (Figure~\ref{fig:voxel-inputs}a): within a turn, the placer selects a destination, the carrier delivers the voxel, and the placer and fastener seat and secure it before the other team takes over.
Securing voxels around a gap closes it for good, so a placement that fits the current drawing can block a cell that a later revision adds.

\paragraph{Inputs.}
The drawing stands in for a worksite whose conditions change: revisions extend the target during construction without removing earlier requirements, so agents commit placements before later changes are known.
Each revision is constructed to admit an insertion sequence from the completed preceding design, so future requirements do not by themselves make the task infeasible.
Agents observe their camera views, the current drawing, local information, and received messages (Figure~\ref{fig:voxel-inputs}b), while the realized revision schedule remains hidden.

\paragraph{Choices and viability.}
The placer selects a site among the available candidates.
Inspired by the mechanical alignment guides in NASA's ARMADAS system~\cite{gregg2024ultralight}, we model each successfully seated voxel as exactly aligned with its commanded cell.
The role specifications require the carrier to deliver within the receiver's grasp, the placer to seat the requested voxel, and the fastener to secure the required interfaces.
A placement is viable if the full design, including future revisions, remains completable from the committed structure under the bolt and guide-clearance constraints, as tested by bounded search; carrier and fastener choices are judged against their own specifications.

\paragraph{Intervention points and metrics.}
For the fastener, the first bolt marks release, so its warnings precede or follow a physical commitment.
Each team's CGF is measured over the placement handovers to its fastener.
For TFD, each requested cell is a part whose deviation is the fraction of its released, fastened voxel outside the cell, or one if the cell is empty or its voxel remains held or unsecured.
Scale is the number of released voxels, read at 20, 60, and 100 within the same episodes.

\subsubsection{Reclaimed Brick Construction}
\label{app:brick}
\paragraph{Scenario.}
Four builders, simulated Panda arms in MuJoCo, construct a four-sided tower from reclaimed bricks, each responsible for one wall (Figure~\ref{fig:brick-inputs}a).
Neighboring builders share corners and build on placements left by one another.
A brick can fit its intended site yet leave a gap that later bricks cannot fill or insufficient support for a lintel spanning a window.

\paragraph{Inputs.}
Each episode draws a feasible delivery sequence of reclaimed bricks varying in dimensions and surface damage.
Bricks arrive one at a time.
The target drawing specifies the tower's outline and window openings without prescribing individual brick placements.
Builders observe the current brick, their workspace, the drawing, and received messages (Figure~\ref{fig:brick-inputs}b), while future deliveries remain hidden.

\paragraph{Choices and viability.}
Each builder is assigned one two-course section of its wall at a time.
Within a section, a builder selects a numbered site and orientation, either filling a remaining gap or building on a supported position above.
Contact during release can displace or tilt a brick, and subsequent builders inherit its settled pose.
A brick that settles within tolerance is fixed at its measured pose; one that falls or tilts beyond it is removed before the next turn, spent, with its gap left open, so no episode halts.
A placement meets its specification when the brick rests stably within the required geometry, maintains staggered vertical joints, and preserves the openings.
A lintel must be supported at both ends.
It is viable if the remaining bricks assigned to the wall section can still complete both courses in their delivery order under nominal execution, as tested by search.

\paragraph{Intervention points and metrics.}
Builders can reconsider a placement before pickup, in transit, before release, or after settling.
CGF is measured over settled placements passed on to subsequent builders.
Once a wall section can no longer be completed, all subsequent handovers in that section also count as deviations.
As TFD is defined per task, an unfinished tower is scored by its missing and excess volume; the four walls form a single part, as the drawing specifies the target shape without prescribing individual brick placements.
Missing volume consists of unfilled regions within the target walls, allowing for normal joint clearances.
Excess volume includes protrusions beyond the wall boundaries and intrusions into window openings.
Scale is the number of bricks delivered within the same episode, reaching 160 bricks, five of them lintels, over 16 courses.

\section{Methods}
\label{app:methods}

\subsection{Common Setup}
\label{app:common}
Within each task, methods share the underlying planner, decoding parameters, observations, and memory setting.
Logistics Fulfillment uses Qwen3.8-27B with thinking disabled, while Voxel Assembly and Reclaimed Brick Construction use Qwen3-VL-8B-Instruct.
Logistics Fulfillment and Voxel Assembly use greedy decoding with a fixed seed and a maximum of 512 generated tokens, and Reclaimed Brick Construction decodes greedily within the displayed site and orientation answers.
All comparisons use the Messages setting of Appendix~\ref{app:memory}, with dialogue retained within each turn and access to the agent's own history and received messages.
History is limited to four records in Logistics Fulfillment, twelve turns in Voxel Assembly, and four placement commands per builder in Reclaimed Brick Construction.
At each handover, the producing agent sends a one-line suggestion to the receiving agents.
Response handling and interventions follow the framework in Appendix~\ref{app:implementation}; sample queries appear in Figures~\ref{fig:logistics-inputs}--\ref{fig:brick-inputs}.

\subsection{Baselines}
\label{app:baselines}
No prior method addresses online physical handovers among black-box agents, so none can be run in its original experimental setting here.
We therefore reimplement the core mechanism of each within each task's choices and intervention interface, preserving what it inspects, when it inspects, and how it responds, and give every baseline the same planner, observations, and intervention points as FleetAlign.
Language-model inspectors use the task's planner model unless otherwise specified.

\paragraph{Vanilla Handover.}
Agents execute the task's base graph, passing outputs on without independent inspection or intervention; every other method runs on this protocol.

\paragraph{Geometric Algorithm.}
A geometric recommendation accompanies the planning query without removing or reordering choices, and the planner may choose otherwise.
In Logistics Fulfillment, it recommends a tile to each packer from the public overhead image and the offered tiles by a Deepest-Bottom-Left rule, minimizing occupied or unseen floor coverage, with ties broken by the lowest edge and then the tile number.
In Voxel Assembly, it applies the no-tight-building ordering of ARMADAS assembly planning~\cite{peters2025assembly} to the currently disclosed drawing and the placer's observations.
Among the offered sites, it keeps those that lie in the drawing, close no straight run that still has unfilled required cells, and have every voxel of their predecessor slices fixed, and recommends one of them under a fixed tie-break by cell; where none qualifies, it makes no recommendation.
In Reclaimed Brick Construction, it favors placements that fit the wall and stagger vertical joints, then minimizes the number of gaps too short to accommodate a brick.
Ties favor corner completion, greater overlap with the course below, and fewer remaining gaps, in that order.

\paragraph{Success Detector.}
The Success Detector inspects a completed local output and requests further work when it fails the inspection criteria.
In Logistics Fulfillment, the packer's detector checks whether each placed item touches the tote floor; a refusal triggers replacement of that item and subsequent items from the same turn.
The stacker's detector checks whether the placed tote sits horizontally on its support and requests another placement if it does not.
Both judgments use images of the relevant output.
In Voxel Assembly, the detector checks a seated voxel before fastening, using the placer's camera and a panel of neighboring cells.
It rejects placements outside the current drawing or those closing a gap still required by that drawing, allowing the placer to retract and select another site.
In Reclaimed Brick Construction, the detector checks from camera views whether the released brick rests level on its support and leaves the window openings clear.
A refusal allows the builder to pick up the brick again and reconsider its site and orientation.

\paragraph{Runtime Monitor.}
The Runtime Monitor inspects execution in transit and before release, requesting replanning when the placement appears unable to meet its local conditions.
In Logistics Fulfillment, the packer's monitor checks whether the selected tile remains empty or, when placing onto existing items, whether the item will remain within the safe height.
The stacker's monitor checks whether the supporting tote is level and unobstructed above its rim; placements directly onto the pallet deck require no such check.
In Reclaimed Brick Construction, the monitor checks whether the destination is clear and the brick can land within the wall boundary without obstructing a window.
For a lintel, it also checks support at both ends.
The builder may redirect the held brick to another site at the same height and orientation.
The monitors use current images with the relevant placement identified.

\paragraph{Predictive Verifier.}
Before execution, a role-specific classifier estimates each candidate's immediate failure probability.
It requests replanning when the original exceeds a risk threshold and an alternative reduces predicted risk by at least a fixed gap.
The warning ranks candidates verbally without reporting probabilities.
The classifier combines frozen DINOv2-small image features, reduced by principal component analysis, with public candidate descriptors in a shallow network.
Training uses recorded outcomes on data seeds.
In Logistics Fulfillment, the targets are whether an item remains inside its tote within the safe height or whether a placed tote is seated.
In Reclaimed Brick Construction, the classifier uses top and side views of the brick, a workspace view, the brick dimensions, and the candidate command to predict whether the settled brick meets its local specification.
Thresholds are selected on data seeds under a 10\% false-alarm limit for sound choices.

\paragraph{Geometric Verifier.}
In Voxel Assembly, the Geometric Verifier checks the selected site before execution against the current drawing and assembly-order constraints.
It requests replanning if the site lies outside the drawing, closes a row containing unfilled required cells, or precedes a required predecessor that has not yet been fixed.

\subsection{FleetAlign}
\label{app:fleetalign}
\begin{table}[t]
\centering
\caption{\textbf{FleetAlign's settings and component accuracy.} Each role's candidates $k_r$ beside the original, scenarios $N$, depth $R_r$ (E: end of the tote, S: end of the two-course wall section), value threshold $\tau_r$, replan margin $\epsilon_r$, and the AUC of $\omega$ and $\phi$ read on data seeds each fit did not see; a dash marks a setting or component the role does not use.}
\label{tab:fa-settings}
\label{tab:accuracy}
\small
\setlength{\tabcolsep}{3pt}
\resizebox{\linewidth}{!}{%
\begin{tabular}{@{}ll ccccc cc@{}}
\toprule
Task & Role & $k_r$ & $N$ & $R_r$ & $\tau_r$ & $\epsilon_r$ & $\omega$ AUC & $\phi$ AUC \\
\midrule
\multirow{2}{*}{Logistics Fulfillment} & Packer & 4 & 16 & E & 0.75 & 0 & 0.965 & 0.768 \\
 & Stacker & all & -- & 0 & -- & 0.3 & 0.944 & -- \\
\midrule
Voxel Assembly & Placer & 4 & 16 & 5 & 0.5 & 0 & -- & 0.989 \\
\midrule
Reclaimed Brick Construction & Builder & 4 & 16 & S & 0.75 & 0 & 0.991 & 0.991 \\
\bottomrule
\end{tabular}}
\end{table}
\paragraph{Data.}
FleetAlign is fitted once on data seeds, disjoint from every episode seed, and applied unchanged at every scale; nothing learns once deployed.
In Logistics Fulfillment, scripted packing generates alternative placements from shared states and scripted stacking covers candidate columns and orientations; samples are grouped by data seed into five folds.
In Voxel Assembly, a scripted collector generates candidate placements across different drawings.
In Reclaimed Brick Construction, we simulate alternative placements of the same brick from a shared wall state.

\paragraph{\ocwm{}.}
In Logistics Fulfillment, each role has its own two-branch network over the settled outcome, trained with the losses of Section~\ref{sec:method-world}; the packer's adds a violation head, and the stacker's violation probability is its split-branch probability.
The packer model encodes the item's published size, the candidate tile, and the support beneath it on the tote's height map; the stacker model reads the column's top tote with the commanded orientation, the arriving tote's protrusion, and the column count.
Each model trains for a fixed 150 epochs, and an affine transformation of the packer's violation logit, fitted on out-of-fold logits, calibrates its probability.
In Voxel Assembly, seating has zero pose error, so we use the nominal transition without fitting $\omega$. Each placement outside the drawing available at that rollout step counts as one violation.
In Reclaimed Brick Construction, the four builders share one $\omega$ that predicts pose errors after settling and the probability of a specification violation for both bricks and lintels.

\paragraph{\rqf{}.}
$\phi$ is fitted on the attainability labels of Section~\ref{sec:method-value}, with inconclusive searches excluded, by binary cross-entropy with the within-menu ranking term.
In Logistics Fulfillment, the packer's $\phi$ reads the tote's settled items, the item's published size, and the tile, and is fitted on each decision both at its recorded state and at $\omega$'s predicted state; the stacker has no $\phi$.
In Voxel Assembly, $\phi$ reads features of the destination cell and its neighborhood to estimate whether the assembly remains completable under future drawing revisions.
The builders in Reclaimed Brick Construction share one $\phi$ that estimates whether a placement leaves the current two-course wall section completable in delivery order (Appendix~\ref{app:brick}).

\paragraph{Present state.}
In Logistics Fulfillment, the packer's state is reconstructed from the items and tiles carried out, while the stacker's column tops are estimated from its pictures by an observation model, fitted heads over frozen DINOv2-small features.
In Voxel Assembly, the placer's state is reconstructed from the current drawing and the observed assembly.
In Reclaimed Brick Construction, FleetAlign uses the current brick's dimensions and surface geometry, the measured poses of settled bricks, and the gaps and joints in the wall.

\begin{table}[t]
\centering
\caption{\textbf{Planning cost per episode in Logistics Fulfillment}, at the largest scale over the five test episodes: calls by kind, their total, and their summed latency in minutes; mean $\pm$ standard deviation.}
\label{tab:cost}
\scriptsize
\setlength{\tabcolsep}{2pt}
\resizebox{\linewidth}{!}{%
\begin{tabular}{l cccc cc}
\toprule
Method & Planning & Message & Re-query & Inspection & Total & Minutes \\
\midrule
Vanilla Handover & 307{\tiny$\pm$77} & 263{\tiny$\pm$66} & 0 & 0 & 569{\tiny$\pm$142} & 43.9{\tiny$\pm$8.5} \\
Geometric Algorithm & 327{\tiny$\pm$69} & 281{\tiny$\pm$58} & 0 & 0 & 608{\tiny$\pm$127} & 52.0{\tiny$\pm$8.8} \\
Success Detector & 390{\tiny$\pm$64} & 369{\tiny$\pm$59} & 38{\tiny$\pm$13} & 367{\tiny$\pm$60} & 1164{\tiny$\pm$189} & 122.5{\tiny$\pm$30.8} \\
Runtime Monitor & 338{\tiny$\pm$94} & 316{\tiny$\pm$86} & 149{\tiny$\pm$42} & 892{\tiny$\pm$244} & 1696{\tiny$\pm$464} & 333.2{\tiny$\pm$111.3} \\
Predictive Verifier & 325{\tiny$\pm$46} & 300{\tiny$\pm$43} & 49{\tiny$\pm$7} & 0 & 674{\tiny$\pm$95} & 55.3{\tiny$\pm$6.1} \\
\textbf{FleetAlign} & 393{\tiny$\pm$55} & 336{\tiny$\pm$46} & 245{\tiny$\pm$30} & 0 & 974{\tiny$\pm$131} & 121.7{\tiny$\pm$16.6} \\
\bottomrule
\end{tabular}}
\vspace{10pt}
\centering
\caption{\textbf{Replan margin in Logistics Fulfillment.} Results at the largest scale over five test episodes. Accepted counts warnings followed by a changed choice or output; entries show mean $\pm$ standard deviation, and Halts counts halted episodes.}
\label{tab:replan-margin}
\small
\setlength{\tabcolsep}{3pt}
\resizebox{\linewidth}{!}{%
\begin{tabular}{c ccccc}
\toprule
$\epsilon_r$ & Accepted & CGF$_\text{pack}\downarrow$ & CGF$_\text{stack}\downarrow$ & TFD$\downarrow$ & Halts \\
\midrule
0 (FleetAlign) & 245.2{\scriptsize$\pm$30.0} & 0.774{\scriptsize$\pm$0.034} & 0.425{\scriptsize$\pm$0.240} & 0.295{\scriptsize$\pm$0.167} & 1/5 \\
0.1 & 181.6{\scriptsize$\pm$13.2} & 0.768{\scriptsize$\pm$0.024} & 0.340{\scriptsize$\pm$0.253} & 0.279{\scriptsize$\pm$0.142} & 2/5 \\
0.25 & 104.6{\scriptsize$\pm$6.4} & 0.784{\scriptsize$\pm$0.020} & 0.360{\scriptsize$\pm$0.147} & 0.361{\scriptsize$\pm$0.149} & 2/5 \\
0.5 & 87.4{\scriptsize$\pm$19.4} & 0.800{\scriptsize$\pm$0.014} & 0.500{\scriptsize$\pm$0.141} & 0.416{\scriptsize$\pm$0.121} & 1/5 \\
\bottomrule
\end{tabular}}
\end{table}

\paragraph{Rollout.}
\label{app:fleetalign-inference}
Future inputs are sampled from public distributions and seeded from public state, so a prediction repeats for the same input.
Logistics Fulfillment draws unseen item types without replacement from the public catalogue in random order, up to the tote's item-type count; Voxel Assembly samples subsequent revisions conditioned on the current drawing.
We sample future brick lengths from training sequences that match the deliveries so far and the number of bricks left in the section.
If none match, we use the public supply distribution.
A packer's rollout runs to the tote's end.
A placer's rollout crosses the teams' turns up to its depth, and its score adds a terminal charge of one minus the highest $\phi$ at the leaf, the chance that the design stays attainable.
A builder's rollout runs to the end of the current wall section, including any lintel placement.
FleetAlign estimates the lintel's violation probability from the predicted poses of its supports.

\begin{table}[t]
\centering
\caption{\textbf{Methods with geometric recommendations in Logistics Fulfillment.} Each method alone and with the tile the Geometric Algorithm recommends to every packer (+ GA Recommend.), at the largest scale (359 handovers); Vanilla Handover with it is the Geometric Algorithm baseline of Table~\ref{tab:main}. Entries show mean $\pm$ standard deviation over the five test episodes, $\Delta$ the relative change of the mean from the method alone (green lower, red higher; a dash on the method alone), and bold the lowest mean, including ties.}
\label{tab:ga-combined}
\scriptsize
\setlength{\tabcolsep}{1.6pt}
\resizebox{\linewidth}{!}{%
\begin{tabular}{l cc cc cc}
\toprule
Method & CGF$_\text{pack}\downarrow$ & $\Delta$ & CGF$_\text{stack}\downarrow$ & $\Delta$ & TFD$\downarrow$ & $\Delta$ \\
\midrule
Vanilla Handover & 0.912{\scriptsize$\pm$0.012} & -- & 0.695{\scriptsize$\pm$0.158} & -- & 0.607{\scriptsize$\pm$0.165} & -- \\
\quad + GA Recommend. & 0.862{\scriptsize$\pm$0.012} & {\scriptsize\textcolor{ForestGreen}{$-$5\%}} & 0.590{\scriptsize$\pm$0.165} & {\scriptsize\textcolor{ForestGreen}{$-$15\%}} & 0.559{\scriptsize$\pm$0.178} & {\scriptsize\textcolor{ForestGreen}{$-$8\%}} \\
\midrule
Success Detector & 0.912{\scriptsize$\pm$0.010} & -- & 0.560{\scriptsize$\pm$0.159} & -- & 0.440{\scriptsize$\pm$0.103} & -- \\
\quad + GA Recommend. & 0.865{\scriptsize$\pm$0.013} & {\scriptsize\textcolor{ForestGreen}{$-$5\%}} & 0.390{\scriptsize$\pm$0.173} & {\scriptsize\textcolor{ForestGreen}{$-$30\%}} & 0.366{\scriptsize$\pm$0.075} & {\scriptsize\textcolor{ForestGreen}{$-$17\%}} \\
\midrule
Runtime Monitor & 0.899{\scriptsize$\pm$0.027} & -- & 0.640{\scriptsize$\pm$0.159} & -- & 0.525{\scriptsize$\pm$0.158} & -- \\
\quad + GA Recommend. & 0.871{\scriptsize$\pm$0.008} & {\scriptsize\textcolor{ForestGreen}{$-$3\%}} & 0.580{\scriptsize$\pm$0.198} & {\scriptsize\textcolor{ForestGreen}{$-$9\%}} & 0.438{\scriptsize$\pm$0.207} & {\scriptsize\textcolor{ForestGreen}{$-$17\%}} \\
\midrule
Predictive Verifier & 0.911{\scriptsize$\pm$0.011} & -- & 0.495{\scriptsize$\pm$0.216} & -- & 0.471{\scriptsize$\pm$0.144} & -- \\
\quad + GA Recommend. & 0.860{\scriptsize$\pm$0.011} & {\scriptsize\textcolor{ForestGreen}{$-$6\%}} & 0.695{\scriptsize$\pm$0.125} & {\scriptsize\textcolor{BrickRed}{{+}40\%}} & 0.633{\scriptsize$\pm$0.160} & {\scriptsize\textcolor{BrickRed}{{+}34\%}} \\
\midrule
\textbf{FleetAlign} & 0.774{\scriptsize$\pm$0.034} & -- & 0.425{\scriptsize$\pm$0.240} & -- & 0.295{\scriptsize$\pm$0.167} & -- \\
\quad + GA Recommend. & \textbf{0.753}{\scriptsize$\pm$0.024} & {\scriptsize\textcolor{ForestGreen}{$-$3\%}} & \textbf{0.260}{\scriptsize$\pm$0.051} & {\scriptsize\textcolor{ForestGreen}{$-$39\%}} & \textbf{0.189}{\scriptsize$\pm$0.019} & {\scriptsize\textcolor{ForestGreen}{$-$36\%}} \\
\bottomrule
\end{tabular}}
\end{table}

\paragraph{Decision and warning.}
FleetAlign decides at the before-start intervention point, with one chance per turn, by Eq.~\eqref{eq:decision}.
In Logistics Fulfillment, a no-room placement is a fallback case that goes to the rollout, and the stacker, without $\phi$, scores every offered column and orientation by $\omega$ at depth zero; in Voxel Assembly, only the placer is watched.
A builder also falls back to rollout when no regular site is available.
A warning presents the recommendation as a prediction and ranks the offered candidates, leaving the final choice to the planner; FleetAlign's predictions reach later agents only through the acting agent's own message, and every requested replan counts as an intervention.
Table~\ref{tab:fa-settings} lists the settings for each role.

\paragraph{Component accuracy.}
\label{app:fleetalign-accuracy}
Table~\ref{tab:accuracy} evaluates the learned components on data seeds excluded from the corresponding fold's training.
The $\omega$ is assessed against immediate specification violations, and $\phi$ against determinate viability labels.

\section{Additional Experiments}
\label{app:experiments}

\subsection{Cost}
\label{app:cost}
\setcounter{topnumber}{1}
\suppressfloats[t]
\paragraph{Setting.}
We count every language-model call of each method in the five test episodes at the largest scale of Logistics Fulfillment, by kind, with its summed latency; all calls go to the shared planner model, and turns a method adopts from Vanilla Handover's run are counted at their Vanilla Handover values.
FleetAlign's own models and the Predictive Verifier's are not language models: they run small networks over frozen DINOv2-small features.

\paragraph{Results.}
FleetAlign's cost lies in the planner, not in its own models: each accepted warning makes the planner query again, 245 times per episode, which brings FleetAlign's planner time to 121.7 minutes, about the Success Detector's (Table~\ref{tab:cost}).
Inspecting every step is what costs most, taking the Runtime Monitor to 333.2 minutes, nearly three times FleetAlign's, while Vanilla Handover's low cost reflects shorter episodes, all five of which halt.
Within FleetAlign, $\phi$ settles under a third of the packer's decisions on its own, and the rollout takes the rest, including every no-room offer.
In Voxel Assembly, planners act on every FleetAlign warning but on fewer than three in five of the Geometric Verifier's.

\subsection{Replan Margin}
\label{app:replan-margin}
\paragraph{Setting.}
The replan margin $\epsilon_r$ of Eq.~\eqref{eq:decision} sets how much lower a candidate's rollout score must be than the original's before FleetAlign asks the agent to replan, so a larger margin keeps more original choices.
We raise the packer's margin from zero, FleetAlign's setting (Table~\ref{tab:fa-settings}), to 0.1, 0.25, and 0.5 and run the largest scale on the five test episodes (Table~\ref{tab:replan-margin}).

\paragraph{Results.}
A larger margin makes FleetAlign warn less, cutting accepted replans from 245 per episode at zero to 87 at 0.5.
A small margin is harmless: at 0.1, CGF and TFD stay within the spread at zero, though one more episode halts.
Beyond it, the warnings saved are paid for in performance, with TFD rising to 0.361 at 0.25 and 0.416 at 0.5.
FleetAlign is therefore insensitive to a small margin, while cutting its warnings further is not free.

\newpage
\subsection{Methods with Geometric Recommendations}
\label{app:ga-combined}
\paragraph{Setting.}
This experiment asks whether FleetAlign is still needed when the planner already receives a strong geometric heuristic, and whether the two overlap or add up.
The recommendation is the tile that the Geometric Algorithm of Appendix~\ref{app:baselines} suggests to each packer: from the public overhead image and the offered tiles, its Deepest-Bottom-Left rule picks one tile, which is attached to the packer's planning query as a suggestion, without removing or reordering any choice.
Vanilla Handover with this recommendation is the Geometric Algorithm baseline of Table~\ref{tab:main}.
Table~\ref{tab:ga-combined} adds the recommendation to every method at the largest scale on the same five test episodes, while each method still inspects and warns as it does alone.

\paragraph{Results.}
A geometric recommendation helps every method place the current item, lowering packing CGF by 3--6\%, but whether that carries to the end depends on what the method checks.
It lowers Vanilla Handover's TFD by only 8\% and worsens the Predictive Verifier's, whose stacking CGF and TFD rise by 40\% and 34\%.
With FleetAlign, it gives the lowest stacking CGF and TFD of any combination, 0.260 and 0.189, and makes them far steadier across the five episodes.
The recommendation improves where the current item goes, while FleetAlign checks whether that choice leaves later agents room to finish, so FleetAlign complements a geometric planner rather than replacing it.

\end{document}